\pdfoutput=1
\documentclass[a4paper,10pt]{article}
\usepackage[utf8]{inputenc}
\usepackage[T1]{fontenc}
\usepackage{lmodern}
\usepackage[a4paper,top=22mm,bottom=26mm,left=21mm,right=21mm,footskip=11mm]{geometry}
\usepackage{amsmath,amssymb,mathtools}
\usepackage{graphicx}
\usepackage{booktabs,tabularx}
\usepackage{xcolor}
\usepackage{caption}
\usepackage{hyperref}

\definecolor{primary}{RGB}{29,53,87}
\hypersetup{
  colorlinks=true,
  linkcolor=primary,
  citecolor=primary,
  urlcolor=primary
}

\title{Rebel agents in multi-opinion dynamics:\\
global bifurcations and multipolar phase structure}
\author{Taksu Cheon\\
 \small
 Laboratory of Physics, Kochi University of Technology, Tosa Yamada, Kochi 782-8502, Japan}

\date{December 27, 2026}

\begin{document}
\maketitle

\begin{abstract}
We introduce ``rebels'' into the multi-opinion Galam majority-rule model as agents who temporarily turn from floaters into inflexibles in response to a rival camp's majority dominance and revert at a constant rate. With this extension, the system exhibits typical nonlinear phenomena ranging from diverse bifurcations to the onset of chaos. Using analytical and numerical calculations together with finite-population simulations, we clarify how the emergence of this new dynamical structure transforms phenomena known from conventional multi-opinion models, such as minority dictatorship, Duverger exclusion, and the \emph{tertius gaudens} effect. Furthermore, mapping the phase diagram in the parameter space spanned by two inflexible shares in the four-opinion system, we show that, originating from Bogdanov--Takens points, two-party alternation, one-party pulsation, weak- or uncommitted-faction monopoly, upset alternation, and one-party monopoly form coexistence phases, producing features resembling real-world multiparty politics within a multi-opinion dynamical system.
\end{abstract}

\section{Introduction}\label{sec1}

Opinion dynamics, which approaches consensus formation and polarization in social groups from statistical physics, has matured from foundational model surveys~\cite{castellano2009} to unified frameworks~\cite{galam2022}. Recent advances have highlighted experimental demonstrations of critical mass in which committed minorities overturn majority conventions~\cite{centola2018}, formulations of higher-order group interactions beyond pairwise exchanges~\cite{noonan2021,iacopini2022}, and discontinuous transitions and hysteresis in systems with multiple opinions and nonconforming agents~\cite{nowak2021,nowak2022}. In the Galam majority-rule model ($r=3$), introducing a small fraction of inflexibles causes a dictatorship transition in which the entire population is absorbed by the inflexible camp as soon as its share exceeds a critical value~\cite{galam2007,cheon2026multi} (throughout this paper, ``dictatorship'' refers not to political tyranny, but to a dynamical state in which a single opinion camp stably holds the majority and cannot be overturned). In our preceding study of the multi-opinion Galam model~\cite{cheon2026multi}, we established the static skeleton composed solely of inflexibles and floaters: the single-faction dictatorship threshold $a_c^{(m)} = (2m-1) - 2\sqrt{m(m-1)}$ ($17.16\%$ for $m=2$, $10.10\%$ for $m=3$, and $7.18\%$ for $m=4$), together with multi-inflexible exclusion and cusp bifurcation structures. The novelty of the present paper lies in introducing state-dependent rebel agents, who awaken and forget in response to global dominance, onto this static skeleton, and systematically uncovering the resulting dynamical structures: static resistance, invariant closed-curve oscillations, global bifurcations, chaotic behavior, and multiparty coexistence phases.

In real societies, however, people not only conform to the majority; depending on circumstances, they also rebel against it. Indeed, the most interesting transformations in society arise precisely from this spirit of rebellion.

Within opinion dynamics, two nonconforming agent types have been studied to date: contrarians, who oppose the local majority in group discussions~\cite{galam2004}, and balancers, who oppose inflexibles within the discussion group~\cite{cheon2016}. Both types have been shown to exert rich effects on collective dynamics; in particular, contrarians were a landmark contribution in revealing the intrinsic richness latent in opinion dynamics. Indeed, restricting contrarian flips to the current majority in a one-dimensional two-opinion map has already been shown to produce a chaotic basin and staggered alternation~\cite{borghesi2006}. Yet neither type captures the essential nature of real rebels whose behavior shifts in response to the global hegemony of the system as a whole. Here, as an attempt to capture the human spirit of resistance and freedom more faithfully, we formulate \emph{rebels}.

Rebels behave as follows. When an inflexible faction strengthens its dominance, some floaters within the pressured camps harden, resolved not to yield, and become rebels who hold their ground as resisters. Even after the rival camp's dominance recedes, these rebels do not all revert at once; rather, they gradually relax back to the ordinary floater state with a characteristic time constant. Because creation is driven by an external threat (dominance of a rival inflexible camp) while decay proceeds via internal forgetting or inertia, this rebel dynamics is mathematically isomorphic to the antigen--antibody response in biological immunity.

The first question this paper addresses is how the introduction of rebels can block a minority inflexible breakthrough into dictatorship, and under what conditions resistance breaks down. We show that rather than erasing the existing dictatorship fixed point or classical thresholds, rebels generate resistance states (static resistance and teardrop Hopf oscillations, i.e., invariant closed curves) that coexist with dictatorship. At the same time, we show that a fragmentation cutoff stemming from constant forgetting and the majority threshold eliminates symmetric interior resistance at large opinion counts, while transverse instability of the symmetry axis in the three-opinion simplex and metastable escape in finite populations constrain the observable domain of resistance.

We also call attention to the fact that this discrete map, with only two additional parameters, displays a veritable zoo of nonlinear phenomena. Combining analysis and numerics, we trace homoclinic extinction, saddle-node on an invariant curve (SNIC) bifurcations, a codimension-2 Bogdanov--Takens unfolding, subcritical coexistence induced by boundary grazing, chaotic behavior at strong driving, and the coexistence of power alternation and one-party monopoly in a four-opinion multiparty phase diagram.

The paper is organized as follows. Section~\ref{sec2} formulates the model, and Section~\ref{sec3} derives exact analytical formulas for the two-opinion system. Section~\ref{sec4} investigates global bifurcations, the codimension-2 unfolding, boundary grazing, deterministic chaos, and two-parameter phase diagrams. Section~\ref{sec5} analyzes the three-opinion simplex phase space and the four-opinion multiparty election phase diagram and coexistence phases. Section~\ref{sec6} treats the general-$m$ fragmentation cutoff and spontaneous two-party selection for three opinions. Section~\ref{sec7} examines stochastic escape in a finite-population agent-based model (ABM), and Section~\ref{sec8} concludes.

\section{Model Formulation}\label{sec2}

Consider $m$ opinion camps $j \in \{1,\dots,m\}$, of which $k$ camps ($1 \le k \le m$) possess inflexibles. The population share $p_j(t)$ of camp $j$ ($\sum_{j=1}^m p_j(t) = 1$) is decomposed into inflexibles $I_j$ (share $a_j$), rebels $R_j$ (share $h_j(t)$), and floaters $F_j$ (share $f_j(t)$):
\begin{equation}\label{eq1}
  p_j(t) = a_j + h_j(t) + f_j(t), \qquad a_j \ge 0,\; h_j(t) \ge 0,\; f_j(t) \ge 0.
\end{equation}
One discrete time step $t \to t+1$ consists of two stages.

In Stage~1 (relaxation and awakening between discussions), existing rebels $R_j$ revert to floaters $F_j$ of their own camp with probability $\mu \in (0,1]$, while floaters $F_j$ awaken into rebels $R_j$ with probability $\tanh D_j(t) \in [0,1)$ governed by the awakening term $D_j(t)$ reflecting the dominance of rival camps:
\begin{equation}\label{eq2}
  h_j(t+1) = (1 - \mu)\, h_j(t) + \bigl(p_j(t) - a_j - h_j(t)\bigr)\tanh D_j(t).
\end{equation}
The awakening term $D_j(t)$ is given by
\begin{equation}\label{eq3}
  D_j(t) = 2\lambda \sum_{i \neq j} a_i\, \Theta\!\bigl(p_i(t) - \tfrac{1}{2}\bigr)\bigl(p_i(t) - \tfrac{1}{2}\bigr),
\end{equation}
where $\Theta(x)$ is the Heaviside step function, so that rebels in other camps awaken only once a camp's support exceeds the majority threshold $1/2$ (the factor $2$ normalizes the excess to $1$ at $p_i = 1$). Unlike local contrarians or balancers, rebels can be interpreted as sensing society-wide support $p_i(t)$ through polls or media and awakening with an effective sensitivity $\lambda a_i$ proportional to the visible organizational mobilization $a_i$ of the inflexible camp. The model introduces only two additional parameters: the coupling constant $\lambda > 0$ and the forgetting rate $\mu \in (0,1]$. The forgetting rate $\mu$ is the per-step probability that an awakened rebel forgets and reverts to a floater, so its reciprocal $1/\mu$ sets the characteristic memory lifetime (for instance, $\mu = 0.05$ corresponds to about $20$ steps). Meanwhile, although the exact per-step awakening probability is $\tanh D_j(t)$, in the regime mainly studied here $D_j \ll 1$ so that $\tanh D_j \approx D_j$ holds to good accuracy, and the awakening probability is effectively $D_j(t)$ itself. This $D_j(t)$ is the product of the coupling constant $\lambda$, the rival inflexible share $a_i$, and the normalized majority excess $2(p_i - \tfrac{1}{2})$.

The step function $\Theta(p_i - \tfrac{1}{2})$ in Eq.~\eqref{eq3} encodes the behavioral rule that pushback is triggered only when a camp achieves majority hegemony, while dynamically introducing a nondifferentiable switching hyperplane at $p_i = \tfrac{1}{2}$ that gives rise to boundary grazing and subcritical coexistence from Section~\ref{sec4} onward.

In Stage~2 (Galam $r=3$ majority-rule discussion), rebels $R_j$, like inflexibles $I_j$, do not change their opinion during discussion, so the effective inflexible share becomes $\tilde{a}_j(t) = a_j + h_j(t+1)$. Under three-agent majority rule (with all three agents retaining their opinions in a three-way tie), the shares update as
\begin{equation}\label{eq5}
  p_j(t+1) = \tilde{a}_j(t) + \bigl(p_j(t) - \tilde{a}_j(t)\bigr)\bigl(1 - S(t)\bigr) + \left(1 - \sum_{\ell=1}^m \tilde{a}_\ell(t)\right) p_j(t)^2,
\end{equation}
where $S(t) = \sum_{\ell=1}^m p_\ell(t)^2$. Without rebels ($\lambda = 0$) and with a single inflexible camp ($k=1$), the critical threshold for dictatorship in the symmetric subspace $p_2 = \dots = p_m$ is
\begin{equation}\label{eq6}
  a_c^{(m)} = (2m - 1) - 2\sqrt{m(m - 1)},
\end{equation}
which takes the values $17.16\%$ for $m=2$, $10.10\%$ for $m=3$, and $7.18\%$ for $m=4$~\cite{cheon2026multi}. In the symmetric configuration $k=m$ ($a_1 = \dots = a_m = a$), the equal-share state is always stable above $a_{\mathrm{sym}}^{(m)} = \frac{1}{2m}$. Because $1-\mu \in [0,1)$ and $\tanh D_j \in [0,1)$, Eqs.~\eqref{eq2} and \eqref{eq5} preserve $0 \le h_j(t) \le p_j(t) - a_j$ and $\sum_j p_j(t) = 1$ for all parameters (in the finite-population ABM, the one-step conditional expectation approaches Eq.~\eqref{eq5} at $O(N^{-1})$, while individual realizations carry $O(N^{-1/2})$ stochastic fluctuations; see Section~\ref{sec7} and Appendix~\ref{appB}).

Conceptually, the core of the present model is to add a state variable $h_j(t)$ that moves back and forth between the inflexible and floater states to the static dichotomy between inflexibles and floaters in the conventional Galam model. The choice of the awakening term $D_j(t)$, specifying which camp's majority dominance triggers floaters to harden, defines the behavioral class. Hardening in opposition to another camp's majority dominance (the tyranny of the majority) defines the rebel type of this paper (Albert Camus's \emph{The Rebel}); within the same framework, reversing the awakening direction so that floaters in the dominant camp itself harden naturally yields other classes such as the power-aligning type (Theodor Adorno et al.'s \emph{The Authoritarian Personality}). From the perspective of dynamical systems, adding this internal degree of freedom $h_j(t)$ that transitions between types expands a monotonic polynomial map into a coupled nonlinear dynamical system capable of generating Hopf bifurcations, invariant closed curves, and multipolar coexistence.

\section{Analysis and Exact Formulas for the Two-Opinion Model (\texorpdfstring{$m=2$}{m=2})}\label{sec3}

\subsection{\texorpdfstring{$m=2, k=1$}{m=2, k=1}: Interior Fixed-Point Ceiling and Teardrop Invariant Closed Curves}\label{sec3a}
For $a_1 = a, a_2 = 0$, we have $h_1(t) \equiv 0$, and with $p_2 = 1 - p_1$ Eqs.~\eqref{eq2}--\eqref{eq5} reduce to a two-dimensional map in $(p_1, h_2)$ (in the explicit maps written out below, all $p_j, h_j$ on the right-hand side denote values at step $t$):
\begin{equation}\label{eq_m2k1}
  \begin{aligned}
    h_2(t+1) &= (1 - \mu)\,h_2 + (1 - p_1 - h_2)\tanh\!\Bigl(2\lambda a\,\Theta\!\bigl(p_1 - \tfrac{1}{2}\bigr)\bigl(p_1 - \tfrac{1}{2}\bigr)\Bigr), \\
    p_1(t+1) &= 3p_1^2 - 2p_1^3 + a\,(1 - p_1)^2 - h_2(t+1)\,p_1^2.
  \end{aligned}
\end{equation}

Because $D_2 = 0$ for $p_1 \le 1/2$, the no-rebels ($\lambda=0$) lower stable branch ($h_2 = 0$) and the critical threshold $a_c^{(2)} = 3 - 2\sqrt{2} \approx 17.16\%$ remain invariant regardless of $(\lambda,\mu)$. Moreover, the dictatorship fixed point $(p_1^*, h_2^*) = (1, 0)$ has eigenvalues $\{0, 1-\mu\}$ for all $(a,\lambda,\mu)$ and is always locally stable. Interior resistance states therefore emerge in bistable or tristable coexistence with dictatorship. In the strong-drive limit $\lambda \to \infty$ for $m=2, k=1$, we have $h_2^* = (1-p_1)/(1+\mu)$ for $p_1 > 1/2$, which yields the exact upper existence ceiling for the interior fixed point (Appendix~\ref{appA}):
\begin{equation}\label{eq7}
  a_{\max}(\mu) = \begin{cases}
    \dfrac{\bigl(\sqrt{1+2\mu} - \sqrt{\mu}\bigr)^2}{1 + \mu} & \bigl(0 < \mu \le \tfrac{1}{2}\bigr), \\[8pt]
    \dfrac{1}{2(1 + \mu)} & \bigl(\tfrac{1}{2} < \mu \le 1\bigr).
  \end{cases}
\end{equation}
This gives $81.98\%$ at $\mu = 0.01$, $64.85\%$ at $\mu = 0.05$, $55.20\%$ at $\mu = 0.10$, $33.33\%$ at $\mu = 0.50$, and $25.00\%$ at $\mu = 1$.

\begin{figure}[!htbp]
  \centering
  \includegraphics[width=0.76\linewidth]{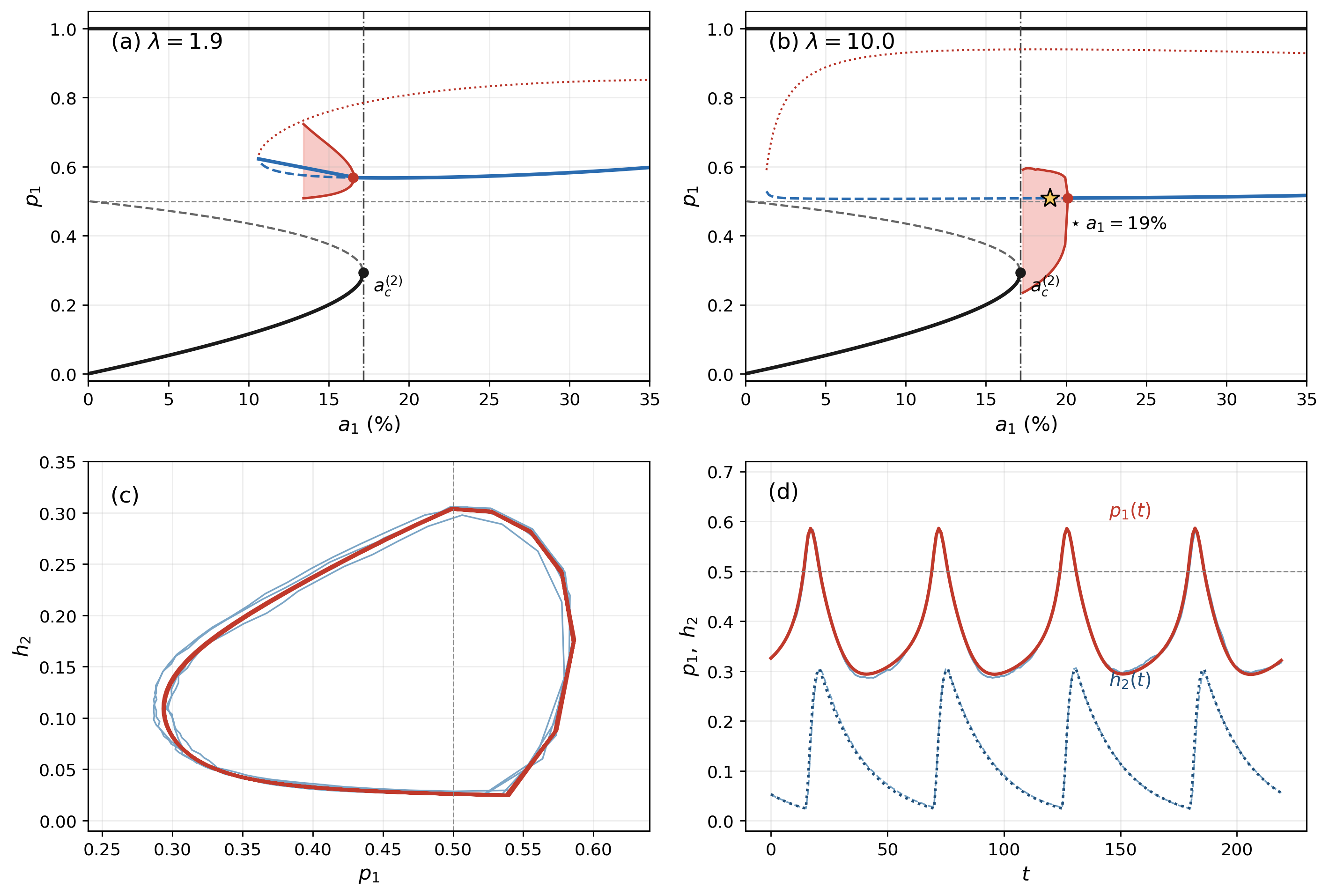}
  \caption{Bifurcation diagrams for $m=2, k=1$ ($\mu=0.05$) and $N=30{,}000$ ABM verification. (a) $\lambda=1.9$, (b) $\lambda=10.0$ (solid black: dictatorship and no-rebels lower stable branch; dashed gray: saddle; solid/dashed blue: stable/unstable rebel interior fixed-point branches; red band: LC amplitude; black dot: $a_c^{(2)}=17.16\%$; red dot: $a_{\mathrm{NS}}$; star: $a_1=19\%$). (c)(d) Trajectory and time series at the star point (solid red: mean-field $p_1$; light blue: ABM; dotted blue: $h_2$).}
  \label{fig1}
\end{figure}

For $\mu \lesssim 0.15$, the interior fixed point undergoes a discrete Hopf bifurcation (mathematically a Neimark--Sacker, NS, bifurcation), giving birth to asymmetric teardrop-shaped invariant closed curves (which correspond to periodic or quasiperiodic orbits in discrete time, abbreviated LC in figure labels by convention) composed of slow decay in $p_1 < 1/2$ and rapid awakening in $p_1 > 1/2$. Figure~\ref{fig1} shows the bifurcation diagrams at $\mu = 0.05$ (tristable Hopf oscillation at $\lambda = 1.9$ and bistable Hopf oscillation at $\lambda = 10.0$) together with $N = 30{,}000$ ABM verification at the star point ($a_1 = 19\%, \lambda = 10$). The mean-field map and the ABM agree closely in both phase-space trajectories and time series.

\subsection{Exact Boundaries of the Symmetric \texorpdfstring{$m=2, k=2$}{m=2, k=2} Model}\label{sec3b}
\begin{figure}[!htbp]
  \centering
  \includegraphics[width=0.90\linewidth]{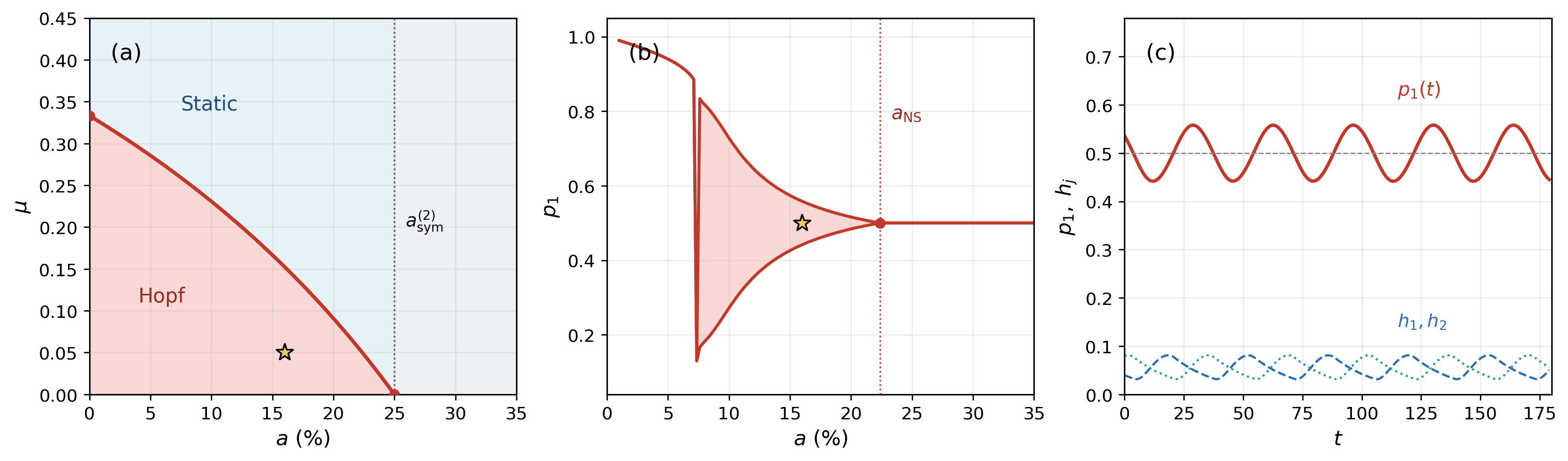}
  \caption{Exact boundaries of the symmetric $m=2, k=2$ model. (a) $(a,\mu)$ phase diagram (light red: Hopf oscillation; light blue: static resistance; light gray: $a>25\%$; solid red: $\mu_H(a)$; star: $(16\%, 0.05)$). (b) Bifurcation diagram at $(\lambda,\mu)=(2.0, 0.05)$ (red band: oscillation amplitude; red dot: $a_{\mathrm{NS}}$). (c) Time series at the star point (solid red: $p_1$; dashed blue and dotted green: $h_1, h_2$).}
  \label{fig2}
\end{figure}

In the symmetric system $a_1 = a_2 = a$, setting $p_2 = 1 - p_1$ gives the three-dimensional map in $(p_1, h_1, h_2)$:
\begin{equation}\label{eq_m2k2}
  \begin{aligned}
    h_1(t+1) &= (1 - \mu)\,h_1 + (p_1 - a - h_1)\tanh\!\Bigl(2\lambda a\,\Theta\!\bigl(\tfrac{1}{2} - p_1\bigr)\bigl(\tfrac{1}{2} - p_1\bigr)\Bigr), \\
    h_2(t+1) &= (1 - \mu)\,h_2 + (1 - p_1 - a - h_2)\tanh\!\Bigl(2\lambda a\,\Theta\!\bigl(p_1 - \tfrac{1}{2}\bigr)\bigl(p_1 - \tfrac{1}{2}\bigr)\Bigr), \\
    p_1(t+1) &= 3p_1^2 - 2p_1^3 + \bigl(a + h_1(t+1)\bigr)(1 - p_1)^2 - \bigl(a + h_2(t+1)\bigr)\,p_1^2.
  \end{aligned}
\end{equation}
In this system, the $2\times 2$ Jacobian for antisymmetric perturbations $(\delta p, h_1 - h_2)$ around the symmetric fixed point $(p_1^*, h_1^*, h_2^*) = (\frac{1}{2}, 0, 0)$ has a $\lambda$-independent determinant $\det J = (\frac{3}{2} - 2a)(1-\mu)$. Consequently, all three local bifurcation boundaries, namely pitchfork (PF), Hopf (NS), and period-doubling (Flip), are obtained in closed form (Appendix~\ref{appA}):
\begin{equation}\label{eq8}
  \lambda_{\mathrm{PF}}(a, \mu) = \mu\,\frac{1 - 4a}{a(\frac{1}{2} - a)}, \qquad
  \mu_H(a) = \frac{1 - 4a}{3 - 4a} \quad \bigl(0 < a < \tfrac{1}{4}\bigr), \qquad
  \lambda_{\mathrm{Flip}}(a, \mu) = \frac{2(2 - \mu)(\frac{5}{2} - 2a)}{a(\frac{1}{2} - a)}.
\end{equation}
In particular, the local Hopf boundary $\mu_H(a)$ is independent of $\lambda$, and across a broad portion of the unstable domain $\mu < \mu_H(a)$ stable symmetric invariant closed curves (pendulum oscillations in which the two camps alternate dominance and rebel awakening) emerge (Fig.~\ref{fig2}). Furthermore, the third formula $\lambda_{\mathrm{Flip}}$ provides the gateway to chaotic behavior in the strong-drive limit (Section~\ref{sec4b}).

\section{Global Bifurcations, Codimension-2 Unfolding, Grazing, and Chaos}\label{sec4}

With only two additional parameters $(\lambda,\mu)$, the piecewise-smooth discrete map of this model exhibits not only local Hopf and period-doubling bifurcations, but also a rich variety of global bifurcations and nonlinear phenomena. We examine them in turn below.

\subsection{Homoclinic Extinction, SNIC Bifurcation, and Subcritical Unstable Closed Curves}\label{sec4a}
\begin{figure}[!htbp]
  \centering
  \includegraphics[width=0.80\linewidth]{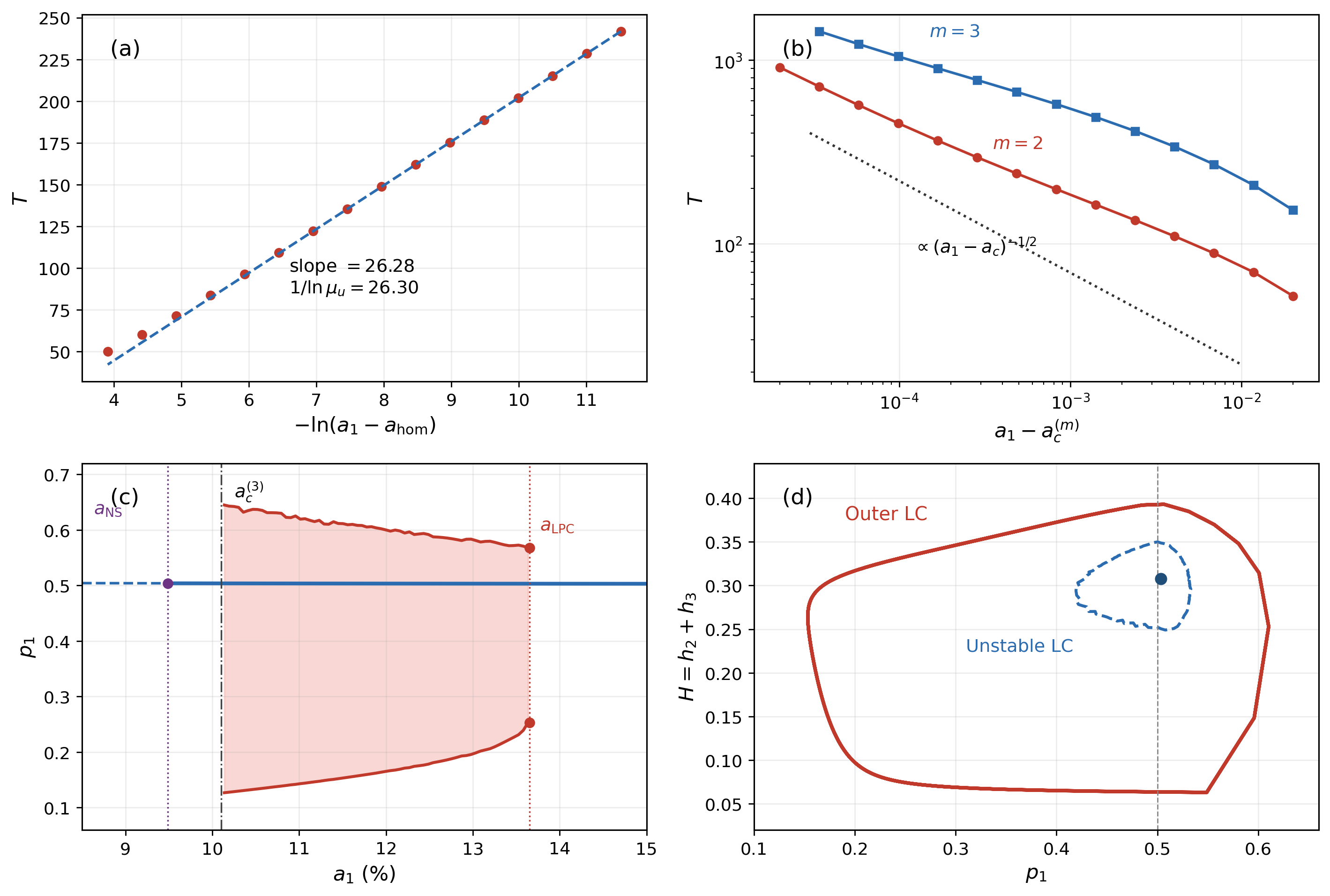}
  \caption{Global bifurcations and subcritical coexistence. (a) Logarithmic period divergence at homoclinic extinction ($m=2, \lambda=1.9, \mu=0.05$; dashed slope $26.30$). (b) SNIC period divergence (red dots: $m=2$; blue squares: $m=3$; dotted slope $-1/2$). (c) Subcritical coexistence window ($m=3, \lambda=20, \mu=0.01$; blue: interior fixed point; red: outer LC amplitude; purple dot: $a_{\mathrm{NS}}$; red dot: $a_{\mathrm{LPC}}$). (d) Nested structure at $a_1=11.5\%$ ($H=h_2+h_3$; dashed blue: unstable LC; solid red: stable LC).}
  \label{fig3}
\end{figure}

The left-edge extinction of the oscillation band for $k=1$ is governed by two distinct global bifurcations depending on whether $a < a_c^{(m)}$ or $a = a_c^{(m)}$ (Fig.~\ref{fig3}, Table~\ref{tab1}).

In the tristable Hopf oscillation band at $m=2, \lambda=1.9, \mu=0.05$, the right edge is a supercritical Hopf point at $a_{\mathrm{NS}} = 16.5848\%$. At the left edge $a_{\mathrm{hom}} = 13.2695\% \pm 10^{-4}\%$, homoclinic extinction is numerically identified as the invariant closed curve collides with the upper saddle on the dictatorship separatrix ($p_u = 0.7308, h_u = 0.1880$, eigenvalues $\mu_u = 1.03876, \mu_s = 0.66975$). In addition to direct verification of the reversal of the upper saddle's unstable manifold across $a_{\mathrm{hom}}$ and fit-range sensitivity checks (Appendix~\ref{appB}), the oscillation period $T(a) = c_0 - c_1 \ln(a - a_{\mathrm{hom}})$ in the asymptotic range $\Delta a \in [10^{-5}, 5\times 10^{-4}]$ ($n=14$ points) yields slope $c_1 = 26.262 \pm 0.005$ (intercept $c_0 = -60.58 \pm 0.05,\; 1 - R^2 < 10^{-6}$; Fig.~\ref{fig3}a), consistent with the theoretical value $1/\ln\mu_u = 26.299$.

\begin{table}[!htbp]
  \centering
  \caption{Numerical summary of local and global bifurcation points for $k=1$ (IC denotes invariant closed curve, abbreviated LC in figure labels).}
  \label{tab1}
  \begin{tabularx}{\linewidth}{l>{\hsize=0.85\hsize}X>{\hsize=0.95\hsize}X>{\hsize=1.20\hsize}X}
    \toprule
    Parameters & Bifurcation type & Critical values & Period divergence and features \\
    \midrule
    $m=2, \lambda=1.9, \mu=0.05$ & Supercritical Hopf (right) / Homoclinic (left) & $a_{\mathrm{NS}} = 16.6\%$, $a_{\mathrm{hom}} = 13.3\%$ & Log divergence: fitted slope $26.26 \pm 0.01$ (theory $1/\ln\mu_u = 26.30$) \\
    $m=2, \lambda=10.0, \mu=0.05$ & Supercritical Hopf (right) / SNIC (left) & $a_{\mathrm{NS}} = 20.1\%$, $a_c^{(2)} = 17.2\%$ & Inverse-square-root law $T \propto (a - a_c^{(2)})^{-1/2}$ \\
    $m=3, \lambda=20.0, \mu=0.01$ & Subcritical Hopf / SNIC (left) / LPC (right) & $a_{\mathrm{NS}} = 9.49\%$, $a_c^{(3)} = 10.1\%$, $a_{\mathrm{LPC}} = 13.7\%$ & Nested coexistence of stable spiral, unstable IC, and outer teardrop IC \\
    \bottomrule
  \end{tabularx}
\end{table}

By contrast, for the large-amplitude teardrop invariant closed curves rising vertically just above $a_c^{(m)}$ ($m=2, \lambda=10, \mu=0.05$ and $m=3, \lambda=20, \mu=0.01$), the lower turn of the trajectory passes through the bottleneck of the lower saddle-node born at $a = a_c^{(m)}$, so the period diverges as $T(a) = T_0 + C(a - a_c^{(m)})^{-1/2}$ (Fig.~\ref{fig3}b). Indeed, at $a = a_c^{(2)}$ for $m=2$, the lower saddle-node $(p^*, h_2^*) = (1 - 1/\sqrt{2}, 0) = (0.2929, 0)$ has exact eigenvalues $\{1, 1-\mu\}$, and the local one-dimensional expansion along $h_2 = 0$, $p' - p \approx \frac{1}{2}\Delta a + \sqrt{2}(p - p^*)^2$, predicts a bottleneck coefficient $\pi\, 2^{1/4} = 3.736$, matching the numerical fit $C = 3.752 \pm 0.006$ ($T_0 = 71.5 \pm 1.9, R^2 = 0.99997$ over $\Delta a \in [2\times 10^{-6}, 2\times 10^{-3}]$) to within $0.4\%$. On the $\Delta a < 0$ ($a < a_c^{(2)}$) side, this saddle-node splits into a stable node and a saddle on the invariant line $h_2 = 0$, trapping trajectories in the lower basin so that no large-amplitude teardrop invariant closed curve exists. This is the discrete-time counterpart of the saddle-node on an invariant curve (SNIC) bifurcation (Appendix~\ref{appB}).

Furthermore, on the symmetric subspace $p_2 = p_3$ (transversely unstable in the full simplex; Section~\ref{sec5a}) at $m=3, \lambda=20, \mu=0.01$, the Hopf point of the interior fixed point $a_{\mathrm{NS}} = 9.4852\%$ lies to the left of $a_c^{(3)} = 10.1021\%$. Across the entire band $a \in (10.1021\%, 13.6526\%)$, the interior fixed point itself remains a linearly stable spiral (Jacobian eigenvalues $|\nu| < 1$; Fig.~\ref{fig3}c). The surrounding large-amplitude teardrop invariant closed curve disappears discontinuously at the right edge $a_{\mathrm{LPC}} = 13.6526\%$ with finite amplitude $\Delta p_1 = 0.263$ ($T = 52.5$; fold bifurcation of closed curves, LPC). Radial bisection of the basin boundary from the stable spiral at $a_1 = 11.5\%$ directly extracts the inner unstable invariant closed curve separating the two attractors (Fig.~\ref{fig3}d).

\subsection{Bogdanov--Takens Codimension-2 Unfolding, Grazing, and Deterministic Chaos}\label{sec4b}
Tracking the interior saddle-node (Fold) curve in the two-parameter $(a_1, \lambda)$ plane for $m=2, k=1, \mu=0.05$ numerically identifies a codimension-2 Bogdanov--Takens (BT) point whose parameters $(a_{\mathrm{BT}}, \lambda_{\mathrm{BT}})$ and fixed-point coordinates $(p_{\mathrm{BT}}, h_{\mathrm{BT}}) = (p_1, h_2)$ are
\begin{equation}\label{eq9}
  (a_{\mathrm{BT}}, \lambda_{\mathrm{BT}}) = (9.587\%,\, 2.022), \qquad
  (p_{\mathrm{BT}}, h_{\mathrm{BT}}) = (0.6228,\, 0.1839),
\end{equation}
where both Jacobian eigenvalues equal $+1$ with a nontrivial Jordan block (residual $< 10^{-15}$, distance $+0.1228 > 0$ from the switching line $p_1 = 1/2$ ensuring local $C^\infty$ smoothness, Kuznetsov discrete BT normal-form quadratic coefficients $a_2 = +0.07518 \neq 0,\, b_2 = -1.99838 \neq 0,\, a_2 b_2 = -0.1502 < 0$, and parameter transversality Jacobian $\det DG = -6.86\times 10^{-4} \neq 0$; details in Appendix~\ref{appB}). As shown in Fig.~\ref{fig4}(a), this BT point serves as a core from which a U-shaped Hopf curve (below) and a homoclinic curve (above) branch tangentially off the Fold curve, opening the Hopf oscillation wedge between them.

\begin{figure}[!htbp]
  \centering
  \includegraphics[width=0.94\linewidth]{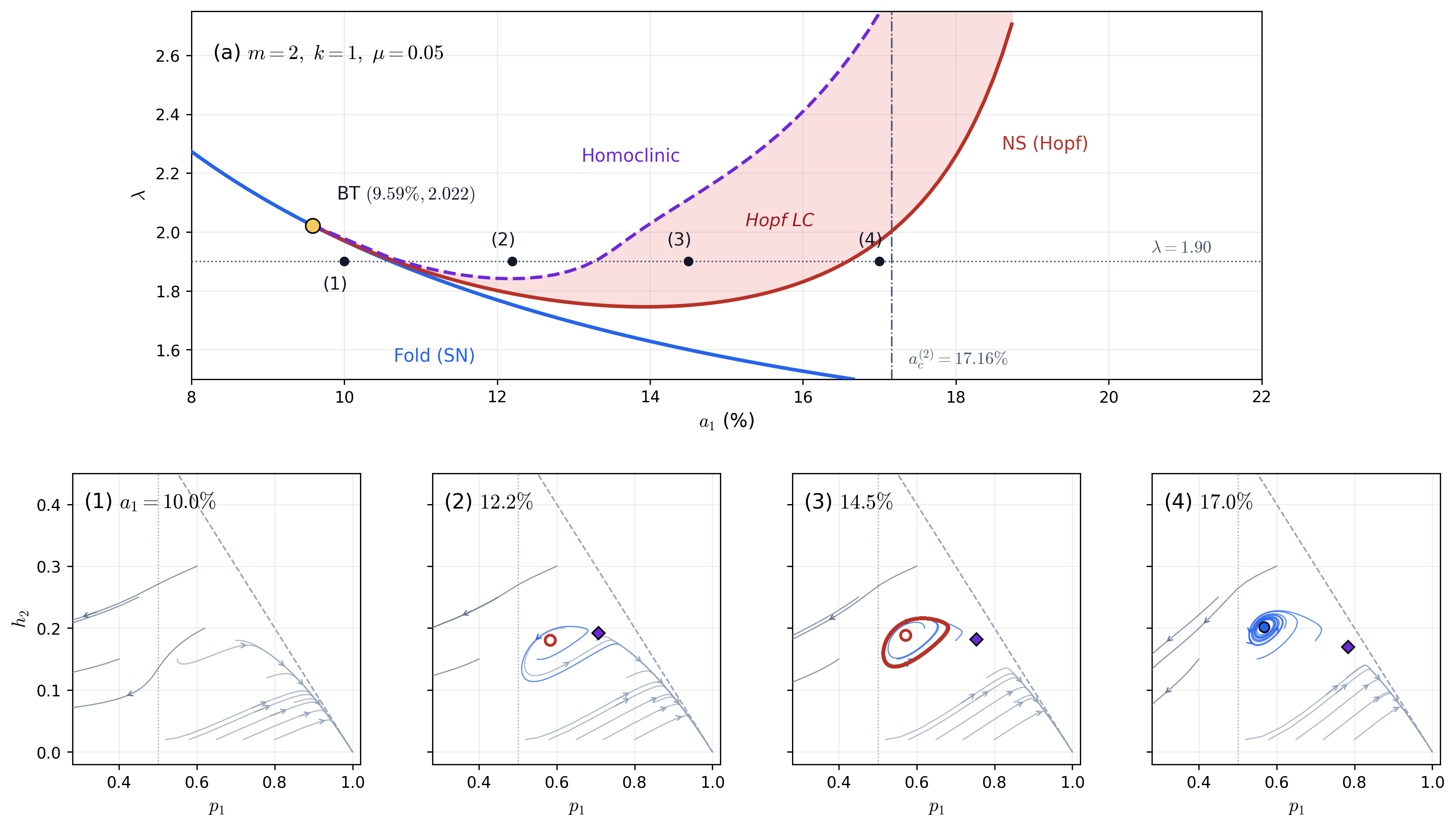}
  \caption{BT unfolding and phase portraits ($m=2, k=1, \mu=0.05$). (a) Bifurcation curves in the $(a_1, \lambda)$ plane (yellow dot: BT point; blue: Fold; red: NS; dashed purple: homoclinic; light red: oscillation region). (1)--(4) $(p_1, h_2)$ phase portraits at four points along $\lambda=1.90$ (diagonal dashed: $h_2=1-p_1$; vertical dotted: $p_1=1/2$; open/blue dots: unstable/stable spirals; purple diamond: saddle; thick red: stable LC).}
  \label{fig4}
\end{figure}

To inspect the phase-space reorganization around the BT point, the bottom row of Fig.~\ref{fig4} displays four $(p_1, h_2)$ phase portraits along the horizontal slice $\lambda = 1.90$. (1) At $a_1 = 10.0\%$ (left of Fold), no interior fixed point exists yet, and all trajectories flow to the classical lower fixed point or dictatorship $(1,0)$. (2) At $a_1 = 12.2\%$ (beyond Fold, above the homoclinic curve), an unstable spiral and upper saddle have emerged, but the invariant closed curve has already been destroyed by homoclinic collision, so trajectories spiraling out escape past the saddle. (3) Inside the wedge between the homoclinic and Hopf curves at $a_1 = 14.5\%$, a large-amplitude stable Hopf oscillation (invariant closed curve) encircles the unstable spiral. (4) Crossing the Hopf curve ($a_{\mathrm{NS}} = 16.58\%$) to $a_1 = 17.0\%$, the closed curve shrinks to a point and the interior fixed point stabilizes into a static resistance spiral. These four panels show that the standard discrete-time BT codimension-2 unfolding~\cite{kuznetsov2023} is directly realized in the phase space of opinion dynamics.

\begin{figure}[!htbp]
  \centering
  \includegraphics[width=\linewidth]{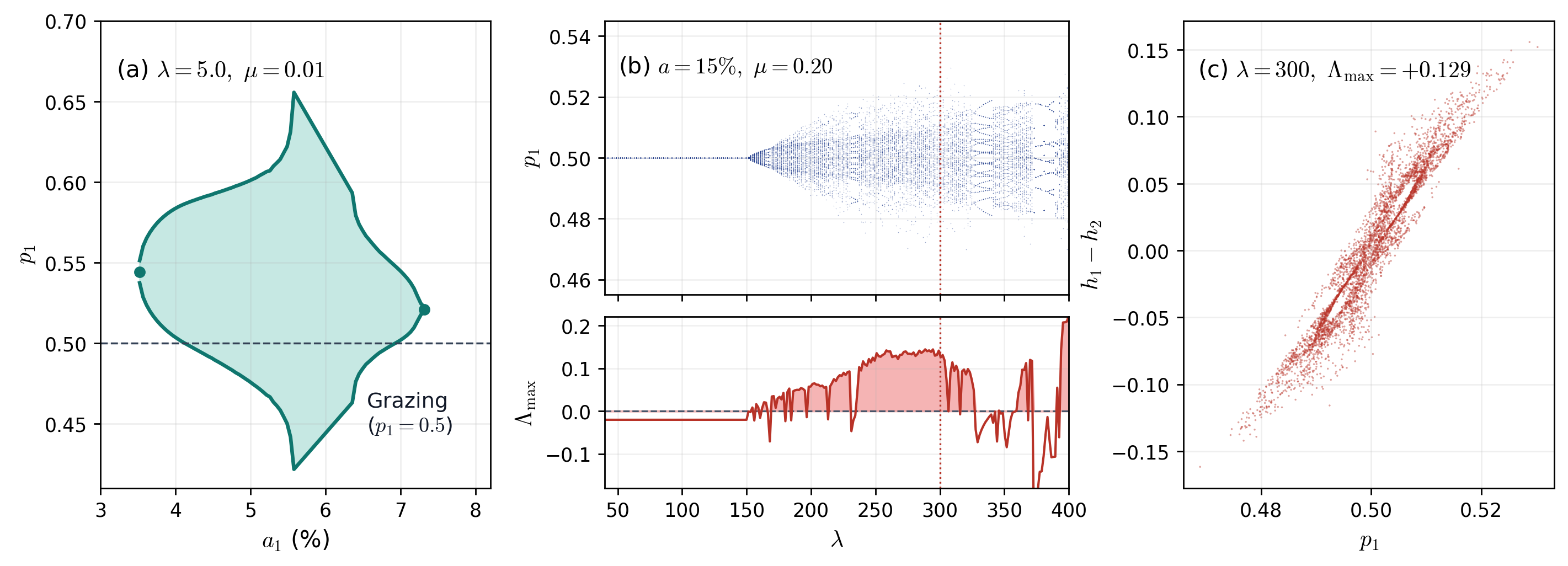}
  \caption{Boundary grazing and deterministic chaos. (a) Grazing at $p_1=0.5$ (dashed line; $m=3, k=1, \lambda=5.0, \mu=0.01$; green band: amplitude; dots: Hopf points). (b) $\lambda$ bifurcation diagram (top) and maximal Lyapunov exponent $\Lambda_{\max}$ (bottom; light red: $\Lambda_{\max}>0$; vertical dotted line: $\lambda=300$) for $m=2, k=2$ ($a=15\%, \mu=0.20$). (c) Strange attractor at $\lambda=300$.}
  \label{fig5}
\end{figure}

Next, Fig.~\ref{fig5} shows boundary grazing~\cite{dibernardo2008} specific to piecewise-smooth maps and deterministic chaos in the strong-drive limit. Following the oscillations along the Hopf curve for $m=3, k=1, \lambda=5.0, \mu=0.01$ in Fig.~\ref{fig5}(a), the local Hopf bifurcation itself is smooth and supercritical, producing small-amplitude oscillations. The moment the lower extremum grazes the threshold line $p_1 = 1/2$, however, the orbit enters the pure-decay region $D_j = 0$ and loses rebels, causing a sudden inflation of amplitude. The large-amplitude teardrop invariant closed curve and subcritical nested coexistence in Figs.~\ref{fig3}(c)(d) are global structures triggered by grazing against the threshold $\Theta(p_1 - 1/2)(p_1 - 1/2)$.

In the strong-drive limit, by contrast, chaotic behavior emerges beyond periodic and quasiperiodic oscillations (unlike the one-dimensional memoryless chaos of one-sided contrarians~\cite{borghesi2006}, it arises here via period doubling in a higher-dimensional map with memory $h_j(t)$). Figure~\ref{fig5}(b) presents the $p_1$ bifurcation diagram (top) and maximal Lyapunov exponent $\Lambda_{\max}$ (bottom; $5{,}000$ transient steps, $400$ tangent-vector alignment steps, then $6{,}000$-step average) versus $\lambda$ for the symmetric $m=2, k=2$ model ($a=15\%, \mu=0.20$). Beyond the period-doubling boundary of Eq.~\eqref{eq8}, $\Lambda_{\max}$ turns positive near $\lambda \approx 155$, forming chaotic bands interspersed with periodic windows ($\lambda \approx 330\text{--}375$). In the $(p_1, h_1 - h_2)$ section at $\lambda = 300$ (Fig.~\ref{fig5}c), a banded chaotic attractor exhibiting repeated stretching and folding appears (a positive maximal Lyapunov exponent is likewise found for $m=2, k=1$ at $\lambda \gtrsim 50$). To verify robustness beyond a single trajectory, we performed analytic one-sided Jacobian QR orthonormalization over $T = 5\times 10^4$ steps after $10^4$ transient steps from eight initial conditions at $\lambda = 300$, obtaining $(\Lambda_1, \Lambda_2, \Lambda_3) = (+0.1294 \pm 0.0017,\, -0.0190 \pm 0.0012,\, -2.0587 \pm 0.0028)$ (Kaplan--Yorke dimension $D_{\mathrm{KY}} \approx 2.05$). Because $\Lambda_2 \le -0.0165 < 0$ across all eight trajectories, the attractor is clearly distinguished from quasiperiodic motion on a two-torus. Furthermore, a $32{,}768$-point Welch power spectrum shows that $93.4\%$ of total power resides in the broadband continuum (normalized spectral entropy $0.8205$; computational details in Appendix~\ref{appB}). For $\lambda \lesssim 20$, $|\Lambda_{\max}| \lesssim 10^{-3}$, consistent with smooth periodic or quasiperiodic motion.

\begin{figure}[!htbp]
  \centering
  \includegraphics[width=0.84\linewidth]{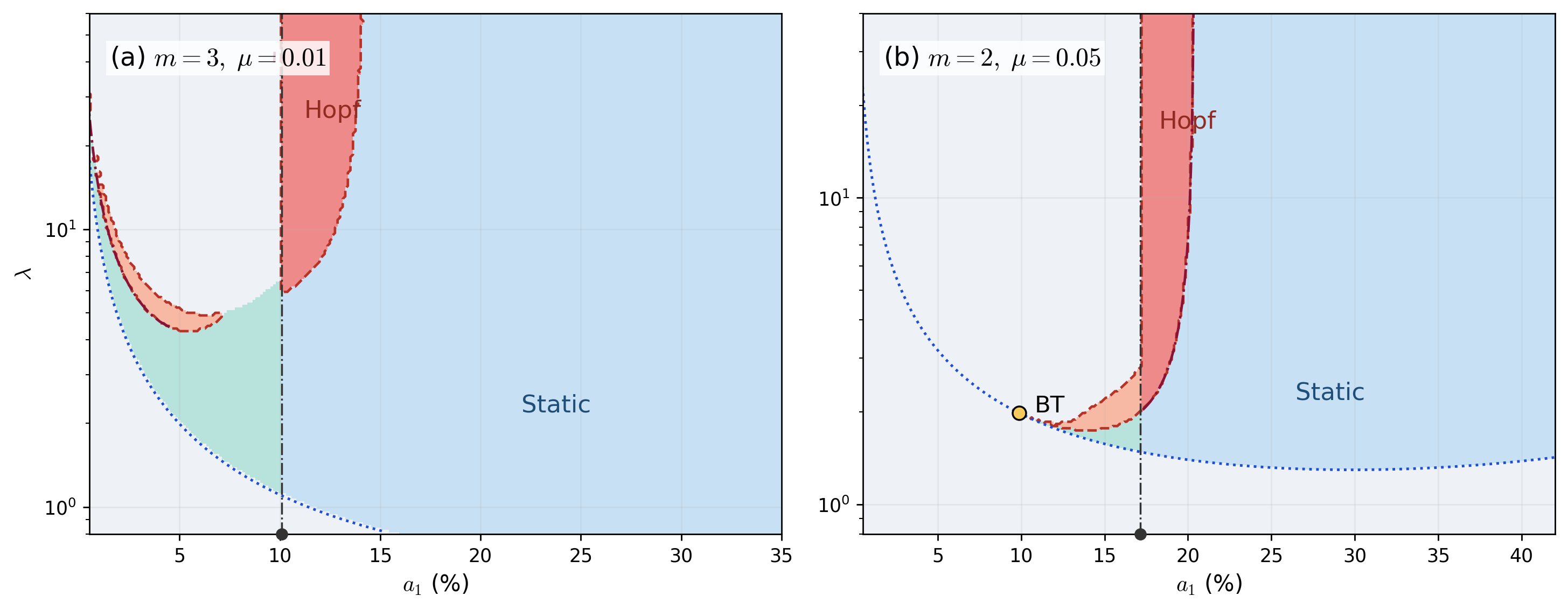}
  \caption{Two-parameter $(a_1, \lambda)$ phase diagrams for $k=1$. (a) $m=3, \mu=0.01$ ($p_2=p_3$), (b) $m=2, \mu=0.05$. Light gray: dictatorship or lower fixed point only; light blue/green: bistable/tristable static resistance; light red/orange: bistable/tristable Hopf oscillation (dashed red: LC boundary; dash-dotted dark red: Hopf curve; dotted blue: Fold curve; black dot: $a_c^{(m)}$; yellow dot: BT point).}
  \label{fig6}
\end{figure}

Figure~\ref{fig6} summarizes these local and global bifurcations in the $(a_1, \lambda)$ two-parameter plane. Both $m=3$ (symmetric subspace $p_2 = p_3$) and $m=2$ share a common T-shaped architecture consisting of a bistable Hopf oscillation pillar to the right of $a_c^{(m)}$ and a tristable Hopf oscillation band extending to the left. As shown in the next section, however, in the full two-dimensional simplex for $m=3$, the symmetric subspace $p_2 = p_3$ tracked in Fig.~\ref{fig6}(a) is a transversely unstable saddle manifold, leading to more intricate basin competition.

\section{Three- and Four-Opinion Phase Structure and Multiparty Election Dynamics}\label{sec5}

In the three- and four-opinion analyses of this section, we label opinion camps $(1, 2, 3, 4) \leftrightarrow (A, B, C, D)$.

\subsection{\texorpdfstring{$m=3$}{m=3} Simplex Phase Space and Transverse Instability of the Symmetric Manifold}\label{sec5a}
For the one-sided case $m=3, k=1$ ($(a_A, 0, 0)$), we have $h_A(t) \equiv 0$, and camps $B$ and $C$ share the common awakening term $D = 2\lambda a_A\,\Theta(p_A - \tfrac{1}{2})(p_A - \tfrac{1}{2})$. Writing $S = p_A^2 + p_B^2 + p_C^2$ ($p_C = 1 - p_A - p_B$), the map reads
\begin{equation}\label{eq_m3k1}
  \begin{aligned}
    h_B(t+1) &= (1 - \mu)\,h_B + (p_B - h_B)\tanh D, \qquad
    h_C(t+1) = (1 - \mu)\,h_C + (p_C - h_C)\tanh D, \\
    p_A(t+1) &= p_A(1 + p_A - S) + a_A\,(p_B^2 + p_C^2) - \bigl(h_B(t+1) + h_C(t+1)\bigr)\,p_A^2, \\
    p_B(t+1) &= p_B(1 + p_B - S) + h_B(t+1)\,(p_A^2 + p_C^2) - \bigl(a_A + h_C(t+1)\bigr)\,p_B^2, \\
    p_C(t+1) &= 1 - p_A(t+1) - p_B(t+1).
  \end{aligned}
\end{equation}

\begin{figure}[!htbp]
  \centering
  \includegraphics[width=\linewidth]{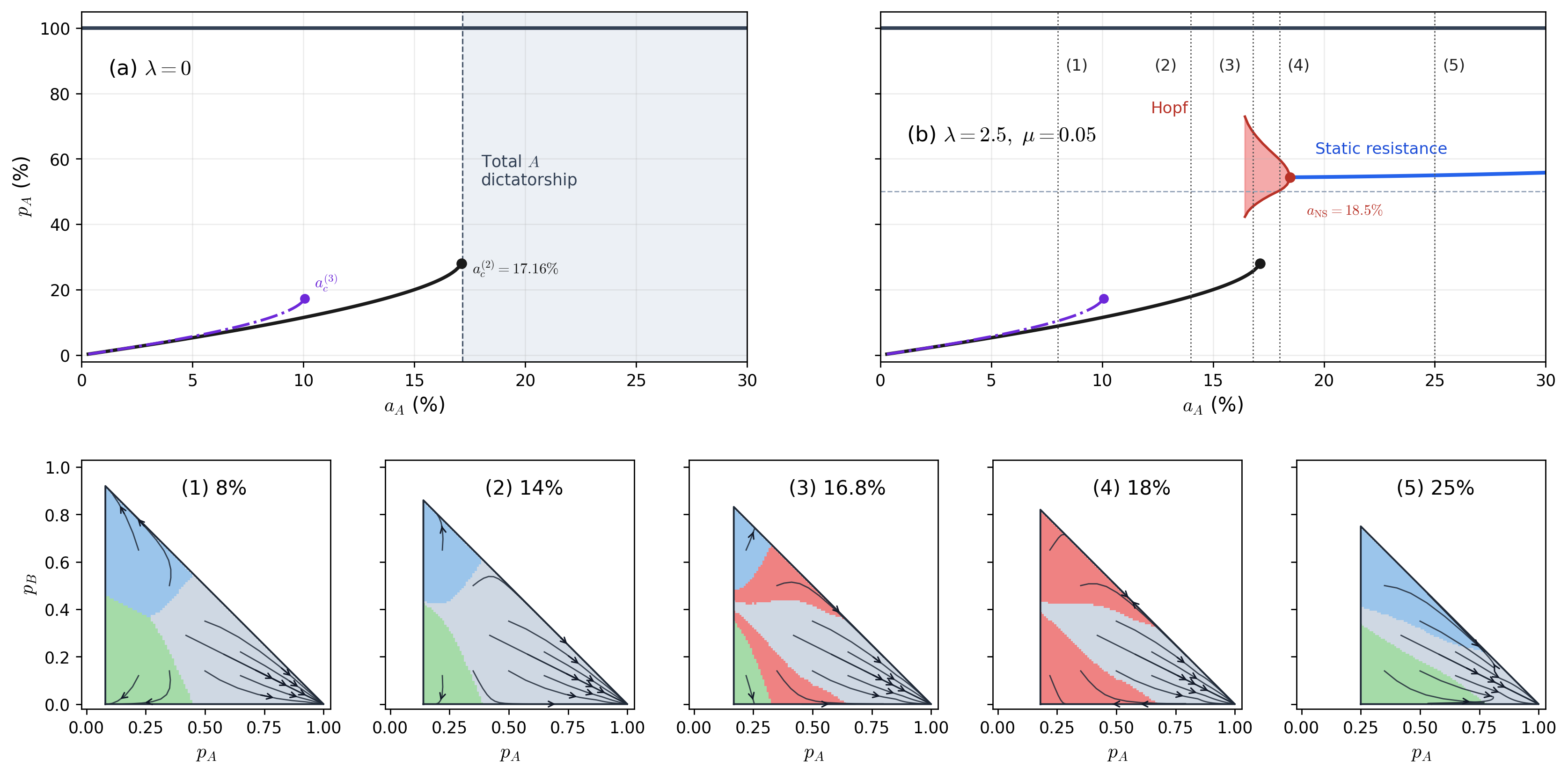}
  \caption{$p_A(a_A)$ bifurcation diagrams for $m=3, k=1$ (top: (a) $\lambda=0$, (b) $\lambda=2.5, \mu=0.05$; red band: oscillation; blue: static resistance) and five simplex slices for (b) (bottom (1)--(5), $h_j(0)=0$). Bottom colors: gray-blue: $A$ dictatorship; blue/green: $B$ or $C$ dominance (including static resistance); red: Hopf oscillation.}
  \label{fig7}
\end{figure}

Figure~\ref{fig7} pairs the $m=3$ $a$-bifurcation diagrams (contrasting $\lambda=0$ with rebels) and five cross sections of the two-dimensional simplex $(p_A, p_B)$ starting from zero initial rebels ($h_j(0) = 0$) for $k=1$.

For $m=3, k=1$ ($(a_A, 0, 0),\, \lambda=2.5, \mu=0.05$; Fig.~\ref{fig7}), the basin of $A$ dictatorship initially expands with $a_A$ from (1) $8\%$ ($46.3\%$) to (2) $14\%$ ($64.6\%$). Yet even before the classical two-opinion edge threshold $a_c^{(2)} = 17.16\%$, at (3) $16.8\%$ the Hopf oscillation phase already intrudes ($30.1\%$ basin area), pushing $A$ dictatorship back to $51.1\%$. At (4) $18\%$, where no-rebels dynamics would collapse completely into $A$ dictatorship, Hopf oscillations occupy a majority of the simplex ($52.0\%$) and block the breakthrough; at (5) $25\%$, static resistance fixed points ($65.3\%$) stabilize and maintain the blockade.

Looking closely at panels (3)--(5) in the bottom row of Fig.~\ref{fig7}, however, a narrow corridor along the symmetric axis $p_B = p_C$ still escapes to $A$ dictatorship above $a_c^{(3)} = 10.10\%$. This occurs because the symmetric subspace $p_B = p_C$ is an unstable saddle manifold in the orthogonal direction $(u=(p_B-p_C)/2, v=(h_B-h_C)/2)$. Indeed, at $m=3, \lambda=20, \mu=0.01, a_A=11.5\%$, the transverse Jacobian at the symmetric interior spiral has eigenvalues $\{0.862, 1.027\}$, and the transverse Lyapunov exponent along the outer teardrop invariant closed curve is $\Lambda_\perp = +0.1817 > 0$. Thus, for $m=3, k=1$ one must clearly distinguish two regimes: (i) restricted to $p_B = p_C$, interior resistance exists as a saddle-type invariant set observable only from strictly symmetric initial conditions; (ii) in the full two-dimensional simplex, generic initial conditions ($p_B \neq p_C$) are repelled off the symmetric axis onto $m=2$ edge Hopf oscillations or static resistance ($p_C = 0$ or $p_B = 0$), leaving only a narrow corridor of balanced opposition near $p_B = p_C$ open to $A$ dictatorship.

\subsection{Unified \texorpdfstring{$m=4$}{m=4} Phase Diagram \texorpdfstring{$(a, a, b, 0)$}{(a, a, b, 0)}: Two-Party, Two-Major--One-Minor, and One-Major--Two-Minor Regimes}\label{sec5b}
\begin{figure}[!htbp]
  \centering
  \includegraphics[width=0.56\linewidth]{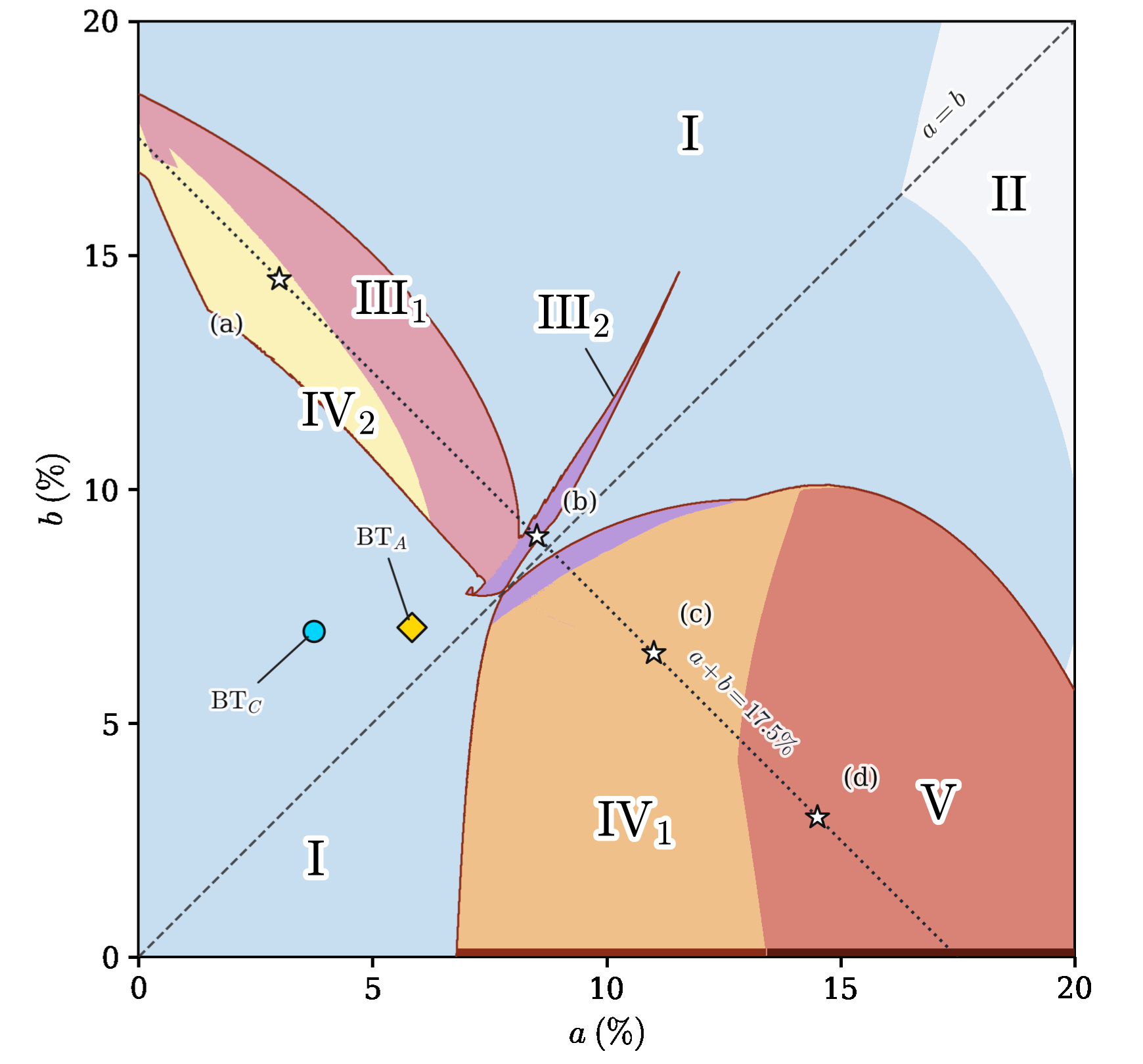}
  \caption{$m=4$ phase diagram $(a, a, b, 0)$ ($\lambda=2.5, \mu=0.05$). Light blue: $\mathrm{I}$ (monopoly); light gray: $\mathrm{II}$ (stalemate); pink: $\mathrm{III}_1$ (dominant pulsation); pale violet: $\mathrm{III}_2$ (inverted pulsation); pale orange: $\mathrm{IV}_1$ (weak-faction coexistence); pale yellow: $\mathrm{IV}_2$ (upset coexistence); pastel coral: $\mathrm{V}$ (two-party alternation). Dashed line: transect $a+b=17.5\%$; stars: the four points in Fig.~\ref{fig9}; yellow diamond: $\mathrm{BT}_A$; cyan circle: $\mathrm{BT}_C$.}
  \label{fig8}
\end{figure}

\begin{figure}[!t]
  \centering
  \includegraphics[width=0.92\linewidth]{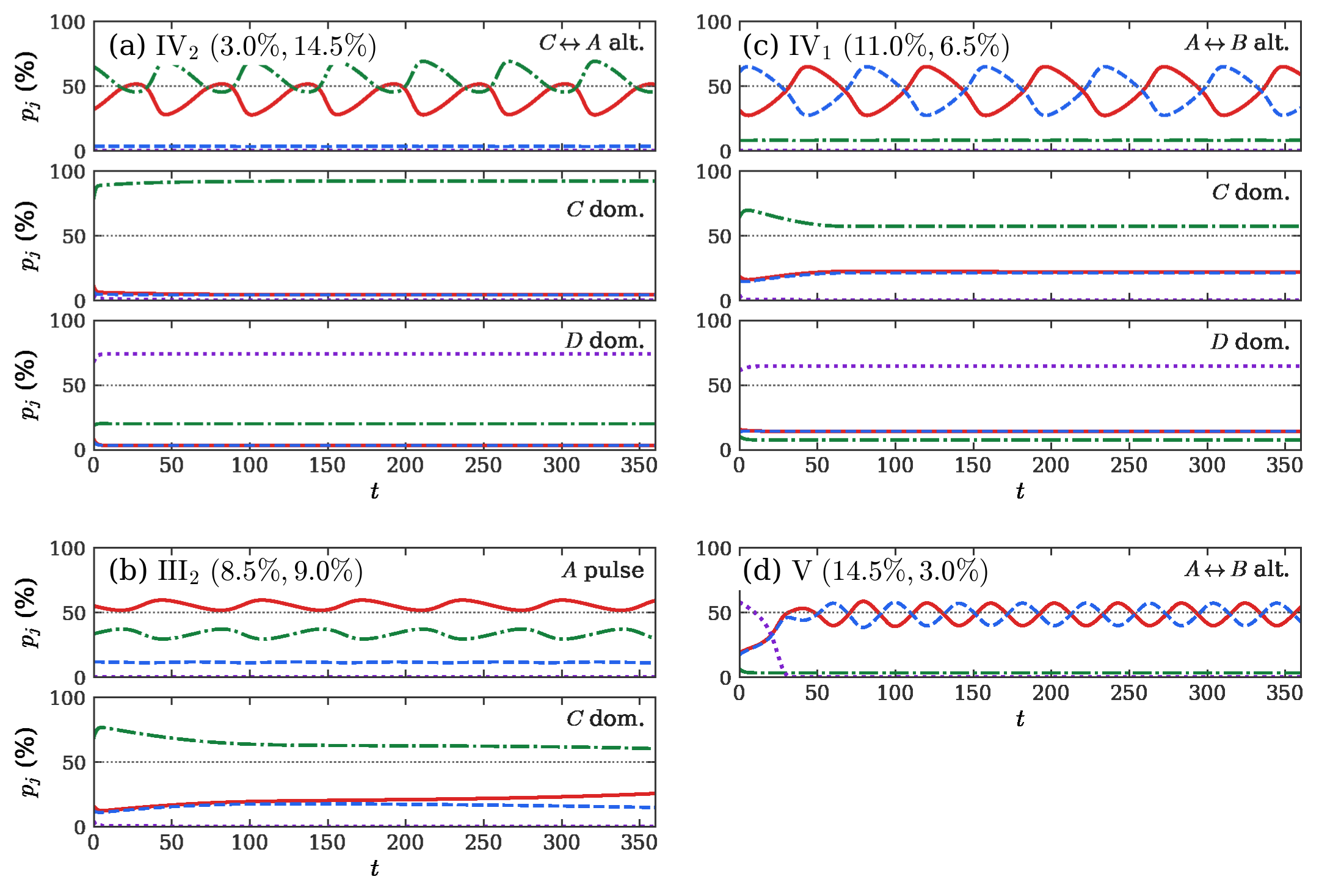}
  \caption{Time series at four points along the transect $a+b=17.5\%$ in Fig.~\ref{fig8} (left column: (a) $\mathrm{IV}_2$, (b) $\mathrm{III}_2$; right column: (c) $\mathrm{IV}_1$, (d) $\mathrm{V}$; coordinates and regimes are labeled in panels). Each strip shows one trajectory from a distinct initial condition; throughout, solid red: $p_A$, dashed blue: $p_B$, dash-dotted green: $p_C$, dotted purple: $p_D$.}
  \label{fig9}
\end{figure}

Setting the fourth camp's inflexible share to zero, $(a, a, b, 0)$ ($\lambda=2.5, \mu=0.05$), brings three fundamental structures of modern politics continuously into a single $(a, b)$ plane (Figs.~\ref{fig8} and \ref{fig9}): the horizontal axis $b=0$ represents a pure two-party core $(a, a, 0, 0)$, the lower-right half $a > b$ represents two major parties and one minor party, and the upper-left half $b > a$ represents one dominant party ($C$) facing two weaker parties ($A, B$) and an uncommitted faction ($D$). Writing the majority excess as $r_i \equiv \Theta(p_i - \tfrac{1}{2})(p_i - \tfrac{1}{2})$, the awakening terms and evolution equations are
\begin{equation}\label{eq_m4}
  \begin{aligned}
    &\mathmakebox[4.6cm][l]{D_A = 2\lambda(a\,r_B + b\,r_C),} D_B = 2\lambda(a\,r_A + b\,r_C), \\
    &\mathmakebox[4.6cm][l]{D_C = 2\lambda a\,(r_A + r_B),} D_D = 2\lambda\bigl(a(r_A + r_B) + b\,r_C\bigr), \\[4pt]
    &h_j(t+1) = (1 - \mu)\,h_j + (p_j - a_j - h_j)\tanh D_j, \\
    &p_j(t+1) = p_j(1 + p_j - S) + \sum_{\ell \neq j}\bigl(\tilde{a}_j\,p_\ell^2 - \tilde{a}_\ell\,p_j^2\bigr) \qquad (j \in \{A, B, C, D\}).
  \end{aligned}
\end{equation}
Here $a_A = a_B = a,\; a_C = b,\; a_D = 0$, $\tilde{a}_j = a_j + h_j(t+1)$, and $S = \sum_{\ell} p_\ell^2$.

Along the limiting horizontal axis $b=0$ (two major, zero minor), the reduced subspace where $C$ and $D$ vanish coincides with $m=2\,(a,a)$, so no pulsation phase appears; as $a$ increases, the system transitions sequentially through (i) one-party monopoly $\mathrm{I}$ ($a < 6.8\%$), (ii) weak-faction coexistence $\mathrm{IV}_1$ ($6.8\% \le a \le 13.3\%$, combining two-party alternation with uncommitted monopoly), (iii) two-party alternation $\mathrm{V}$ ($13.4\% \le a \le 21.8\%$), and (iv) stalemate $\mathrm{II}$ ($a > 21.8\%$). Thus, the essence of coexistence (attrition between two major parties alongside quiet breakthrough by an uncommitted outsider) is already born at $b=0$.

Stepping into $b > 0$, the phase diagram differentiates across the diagonal $a=b$ into two qualitatively distinct pulsation phases ($\mathrm{III}_1, \mathrm{III}_2$) and two coexistence phases ($\mathrm{IV}_1, \mathrm{IV}_2$) (Fig.~\ref{fig8}). Following the dashed transect $a+b=17.5\%$ from upper left to lower right, the phase structure organizes into three regions:
\begin{enumerate}
  \setlength{\itemsep}{2pt}\setlength{\parskip}{0pt}
  \item \emph{One-major--two-minor side ($b > a$):} Near the $b$-axis, in the upset-coexistence phase $\mathrm{IV}_2$ (area $2.9\%$), starting with a small share of $C$ turns $C$'s own inflexible base into fuel for rebellion and drives $C \leftrightarrow A$ upset $50\%$ alternation, whereas starting near $C$ exhausts opposition floaters into a $92.0\%$ lock-in of $C$ and starting near $D$ settles into a $73.9\%$ uncommitted monopoly of $D$ (Fig.~\ref{fig9}a). Bordering it toward the diagonal, in the dominant pulsation phase $\mathrm{III}_1$ (pink; $5.7\%$ for all pulsation phases combined), the dominant camp $C$ pulsates above $50\%$ thanks to its deep inflexible base while one of the weaker camps oscillates in antiphase.
  \item \emph{Diagonal neighborhood ($b \gtrsim a$):} A narrow $A$-pulsation band along the upper edge of $\mathrm{IV}_1$ ($a > b$) crosses the diagonal $a=b$ into $b > a$ to form the tongue-shaped inverted pulsation phase $\mathrm{III}_2$ (pale violet). As seen at $(8.5\%, 9.0\%)$, non-alternating Hopf oscillation of the weaker camp $A$ above $50\%$ ($p_A \in [51.5\%, 59.5\%]$) coexists with static monopoly of the dominant camp $C$ ($55.3\%$; Fig.~\ref{fig9}b).
  \item \emph{Two-major--one-minor side ($a > b$):} In the weak-faction coexistence phase $\mathrm{IV}_1$ (area $13.3\%$), continuous from $b=0$, $A \leftrightarrow B$ $50\%$ alternation ($27.2\text{--}65.0\%$), static monopoly of the weaker camp $C$ ($57.1\%$), and static monopoly of the uncommitted camp $D$ ($64.5\%$) coexist as three attractors (Fig.~\ref{fig9}c). At larger $a$, in the two-party alternation phase $\mathrm{V}$ (area $15.1\%$), the escape routes for $C$ and $D$ vanish: even starting $D$ above a majority ($58\%$) collapses into $A \leftrightarrow B$ alternation ($39.7\text{--}57.1\%$; Fig.~\ref{fig9}d).
\end{enumerate}

\begin{figure}[!htbp]
  \centering
  \includegraphics[width=0.75\linewidth]{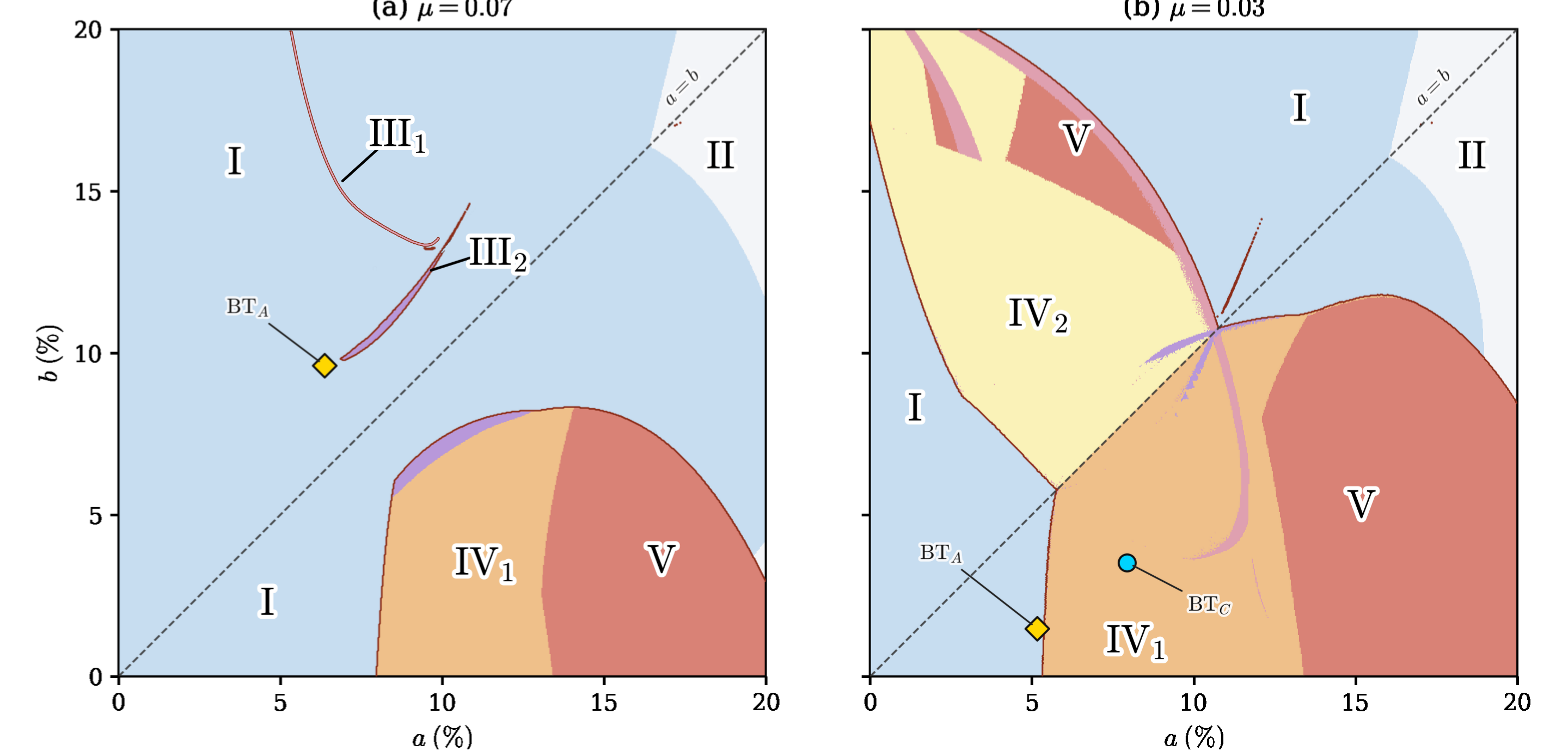}
  \caption{Transformation of the $m=4$ phase diagram $(a, a, b, 0)$ with the forgetting rate $\mu$ at fixed $\lambda=2.5$. (a) $\mu=0.07$: $\mathrm{BT}_C$ retreats to $a<0$, $\mathrm{IV}_2$ vanishes, $\mathrm{III}_1$ survives only as a razor-thin filament (pink), and $\mathrm{III}_2$ (pale violet) attached to $\mathrm{BT}_A$ (yellow diamond) stands out. (b) $\mu=0.03$: $\mathrm{IV}_2$ expands and the alternation phase $\mathrm{V}$ also appears on the $b>a$ side (yellow diamond: $\mathrm{BT}_A$; cyan circle: $\mathrm{BT}_C$).}
  \label{fig10}
\end{figure}

Behind the intricate phase structure of Fig.~\ref{fig8} lie two Bogdanov--Takens points, $\mathrm{BT}_C$ and $\mathrm{BT}_A$, associated with the $C$-monopoly and $A$-monopoly branches, respectively. Varying the forgetting rate $\mu$ brings the origin of this structure into view (Fig.~\ref{fig10}). At $\mu=0.07$, where rebellion fades quickly, $\mathrm{BT}_C$ retreats into the unphysical region $a<0$; upset coexistence $\mathrm{IV}_2$ sinks into the sea of one-party monopoly $\mathrm{I}$ and dominant pulsation $\mathrm{III}_1$ shrinks to a razor-thin filament, leaving $\mathrm{III}_2$, which extends from $\mathrm{BT}_A$, as the prominent pulsation phase. Conversely, at $\mu=0.03$, where rebellion persists longer, upset coexistence $\mathrm{IV}_2$ expands and the alternation phase $\mathrm{V}$, in which two camps take turns holding the majority, also appears on the $b>a$ side.

\subsection{Naturalness of the Parameter Regime: Locus of the Bogdanov--Takens Point}\label{sec5bt}
Looking at the phase diagrams of Sections~\ref{sec4b} and~\ref{sec5b}, one naturally asks what criterion selects the parameter band adopted here (e.g., $\mu = 0.05,\; \lambda = 1.9\text{--}2.5$). This becomes clear by examining where the Bogdanov--Takens (BT) point, which serves as the origin of the diverse bifurcations, can appear in parameter space. Let us consider the simplest case, $m=2, k=1$.

For the five variables consisting of the state coordinates $(p, h) = (p_1, h_2)$ and parameters $(a, \lambda, \mu)$, the BT conditions comprise four equations requiring a fixed point whose Jacobian has a double eigenvalue $+1$:
\begin{equation}\label{eqBTcond}
  F_1(p, h; a, \lambda, \mu) = p, \qquad F_2(p, h; a, \lambda, \mu) = h, \qquad \det J = 1, \qquad \mathrm{tr}\,J = 2.
\end{equation}
The BT locus is therefore a one-dimensional curve: fixing the forgetting rate $\mu$ uniquely determines $a_{\mathrm{BT}}(\mu)$, $\lambda_{\mathrm{BT}}(\mu)$, and $(p_{\mathrm{BT}}, h_{\mathrm{BT}})$. For $m=2, k=1$, floaters of camp 2 awaken in response to the majority dominance of camp 1 ($D_2 = 2\lambda a(p - \tfrac{1}{2})$), and across the entire BT locus $D_{2,\mathrm{BT}} \le 0.07$, remaining in the ``just-awakening'' regime. The exact physical domain where a BT point exists is restricted to
\begin{equation}\label{eqBTlocus}
  0 < \mu < \frac{1}{3}, \qquad 0 < a_{\mathrm{BT}}(\mu) < 14.78\%.
\end{equation}
Where rebel memory does not last even three steps ($\mu \ge 1/3$), no BT point can form regardless of how large the coupling constant is ($a_{\mathrm{BT}} \to 0,\; \lambda_{\mathrm{BT}} \to \infty$ as $\mu \to 1/3$). Even in the long-memory limit $\mu \to 0$, $a_{\mathrm{BT}}$ is bounded above by $14.78\%$ ($p_0 \approx 0.6478$), strictly below the classical Galam threshold $a_c^{(2)} = 17.16\%$.

From the numerical solution of Eq.~\eqref{eqBTcond}, the awakening term $D_{2,\mathrm{BT}}$, inflexible share $a_{\mathrm{BT}}$, and majority excess $p_{\mathrm{BT}} - \tfrac{1}{2}$ along the BT locus are summarized across the entire domain $0 < \mu < \tfrac{1}{3}$ by the compact approximations (with maximum relative error below $4\%$ everywhere):
\begin{equation}\label{eqBTapprox}
  \frac{D_{2,\mathrm{BT}}}{\mu} \approx 1.38\,\frac{1 - 3\mu}{1 + 4\mu}, \qquad
  a_{\mathrm{BT}}(\mu) \approx 0.148\,\frac{(1 - 3\mu)^2}{1 + 2\mu}, \qquad
  p_{\mathrm{BT}} - \frac{1}{2} \approx 0.148\,(1 - 3\mu).
\end{equation}
In the long-memory regime ($\mu \lesssim 0.1$), $D_{2,\mathrm{BT}}/\mu \approx 0.7\text{--}1.3$, so the awakening probability $D_2$ of camp 2 and the forgetting rate $\mu$ balance at roughly $1:1$ ($D_{2,\mathrm{BT}}/\mu \sim 1$). Solving the definition $D_{2,\mathrm{BT}} = 2\lambda_{\mathrm{BT}} a_{\mathrm{BT}}(p_{\mathrm{BT}} - \tfrac{1}{2})$ inversely for the coupling constant gives
\begin{equation}\label{eqBTlam}
  \lambda_{\mathrm{BT}}(\mu) = \frac{D_{2,\mathrm{BT}}}{2\,a_{\mathrm{BT}}\bigl(p_{\mathrm{BT}} - \tfrac{1}{2}\bigr)} \approx 31.7\,\frac{\mu\,(1 + 2\mu)}{(1 - 3\mu)^2\,(1 + 4\mu)},
\end{equation}
with representative values $(a_{\mathrm{BT}}, \lambda_{\mathrm{BT}}) = (13.6\%, 0.33)$ at $\mu = 0.01$, $(9.59\%, 2.02)$ at $\mu = 0.05$, and $(5.98\%, 5.58)$ at $\mu = 0.10$. Because for $m \ge 3$ the dynamics along the $m=2$ boundary edges continue to govern the skeleton of the phase structure after the symmetric axis destabilizes, the characteristic scale at which BT points appear remains unchanged for general $(m, k)$.

In short, the parameters $(\mu = 0.05,\; \lambda = 1.9\text{--}2.5)$ adopted in Sections~\ref{sec4b} and~\ref{sec5b} follow naturally from the condition $D_{2,\mathrm{BT}}/\mu \sim 1$. Dividing back by the product of $a_{\mathrm{BT}} \sim 0.1$ and the normalized majority excess $2(p_{\mathrm{BT}} - \tfrac{1}{2}) \sim 0.2\text{--}0.3$ makes $\lambda_{\mathrm{BT}}$ tens of times larger than $\mu$. Within the present model, phenomena resembling real-world multiparty dynamics arise precisely when the awakening and forgetting of rebels balance at comparable scales.

\subsection{Physical Meaning of Coexistence Phases and Real-World Analogies}\label{sec5c}
The deepest implication of Fig.~\ref{fig8} is that even under an identical social structure (identical inflexible shares), historical initial conditions (path dependence) alone can steer democratic politics into qualitatively different worlds. Two paradoxes underlie these coexistence phases. First, because the awakening term of rival camps is proportional to $a_i\,\Theta(p_i - 1/2)(p_i - 1/2)$ for the leading camp $i$, weaker or uncommitted factions with fewer inflexibles provoke less rebellion when they cross $50\%$, allowing them to consolidate power quietly alongside two-party attrition (weak-faction coexistence $\mathrm{IV}_1$). Second, in a one-dominant-party regime, commanding an overwhelming majority ($83\text{--}98\%$) starves opposition floaters and locks in dominance, yet giving the opposition even a foothold turns the dominant party's own inflexible base into fuel for rebellion, flipping the system into upset alternation despite a several-fold organizational gap (upset coexistence $\mathrm{IV}_2$).

The phases appearing in this single diagram can be read as qualitative analogies to contemporary multiparty politics and social dynamics (Table~\ref{tab_politics}): pendulum two-party alternation (the United States and United Kingdom), the rise of uncommitted outsiders alongside two-party attrition (France in 2017 and Italy's Five Star Movement), above-$50\%$ pulsation of a dominant party (Japan's 1955 system and long-term LDP dominance), rare shock-driven power swings (Japan in 1993 and 2009), and de facto standard battles (inverted pulsation $\mathrm{III}_2$).

\begin{table}[!htbp]
  \centering
  \caption{Qualitative analogies between phases of the $(a, a, b, 0)$ diagram and real-world political or social dynamics.}
  \label{tab_politics}
  \begin{tabularx}{\linewidth}{lXX}
    \toprule
    Phase (symbol) & Model dynamical structure & Real-world analogy \\
    \midrule
    Dominant pulsation ($\mathrm{III}_1$) & Dominant camp pulses without dropping below $50\%$ & Japan's 1955 system and long-term LDP pulsation \\
    Inverted pulsation ($\mathrm{III}_2$) & Organizationally weaker camp pulses above $50\%$ (bistable) & De facto dominance battles in tech standards and platforms \\
    Weak-faction coexistence ($\mathrm{IV}_1$) & Two-party alternation coexists with quiet weak/uncommitted monopoly & 2017 Macron phenomenon (France), Five Star Movement (Italy) \\
    Upset coexistence ($\mathrm{IV}_2$) & $90\%$ dominant lock-in coexists with upset alternation & Japan's 1993 and 2009 power-alternation swings \\
    Two-party alternation ($\mathrm{V}$) & All initial states converge to $A \leftrightarrow B$ $50\%$ alternation & Pendulum two-party systems (US, UK) \\
    \bottomrule
  \end{tabularx}
\end{table}

\section{General-\texorpdfstring{$m$}{m} Fragmentation Cutoff and Spontaneous Two-Party Selection for Three Opinions}\label{sec6}

In this section we analyze, for general opinion count $m$, the structural limit of resistance under a single inflexible camp ($k=1$; Section~\ref{sec6a}), and, by contrast, spontaneous symmetry breaking and two-party selection in the three-opinion system where all camps share equal inflexibles ($k=m=3$; Section~\ref{sec6b}).

\subsection{General-\texorpdfstring{$m$}{m} Fragmentation Cutoff}\label{sec6a}
For general $m \ge 2$ and a single inflexible camp $k=1$, taking $\lambda \to \infty$ on the symmetric subspace $p_2 = \dots = p_m = (1-p_1)/(m-1)$ relates an interior fixed point $p \in (\frac{1}{2}, 1)$ to the inflexible share by
\begin{equation}\label{eq13}
  a(p) = p\left(1 - \frac{\mu(m - 1)\, p}{(1 + \mu)(1 - p)}\right).
\end{equation}
The parenthesis on the right-hand side is positive as $p \to \frac{1}{2}^+$ if and only if $\frac{\mu(m-1)}{1+\mu} < 1$. Hence a symmetric interior fixed point exists in this limit if and only if $m < m_c(\mu)$, with the fragmentation cutoff
\begin{equation}\label{eq14}
  m_c(\mu) = 2 + \frac{1}{\mu}.
\end{equation}
For $m \ge m_c(\mu)$, $a_{\max}^{(m)}(\mu) = 0$ and the symmetric interior resistance fixed point vanishes (this result is specific to the symmetric subspace and the strong-drive limit; general asymmetric trajectories and finite $\lambda$ behave differently).

Because splitting the opposition into $m-1$ small factions dilutes their probability of winning a three-agent majority by $(1-p)^2/(m-1)$, rebel resistance cannot be sustained under excessive multipolar fragmentation. The fragmentation cutoff is thus a combined effect of constant forgetting $\mu$ and the majority trigger. Table~\ref{tab2} and Fig.~\ref{fig11}(a) summarize the interior fixed-point ceiling $a_{\max}^{(m)}(\mu)$ and fragmentation cutoff $m_c(\mu)$ in this limit.

\begin{table}[!htbp]
  \centering
  \caption{Interior fixed-point ceiling $a_{\max}^{(m)}(\mu)$ (\%) and fragmentation cutoff $m_c(\mu) = 2 + 1/\mu$ for $k=1$ on the symmetric subspace at $\lambda \to \infty$.}
  \label{tab2}
  \begin{tabularx}{\linewidth}{lXXXXXX}
    \toprule
    Forgetting rate $\mu$ & $m=2$ & $m=3$ & $m=4$ & $m=5$ & $m=10$ & $m_c(\mu)$ \\
    \midrule
    $0.01$ & $81.98\%$ & $75.54\%$ & $70.96\%$ & $67.34\%$ & $55.52\%$ & $102$ \\
    $0.05$ & $64.85\%$ & $54.45\%$ & $47.76\%$ & $42.86\%$ & $28.57\%$ & $22$ \\
    $0.10$ & $55.20\%$ & $43.65\%$ & $36.71\%$ & $31.82\%$ & $9.09\%$  & $12$ \\
    $0.20$ & $45.14\%$ & $33.33\%$ & $25.00\%$ & $16.67\%$ & $0.00\%$  & $7$ \\
    \bottomrule
  \end{tabularx}
\end{table}

\subsection{Spontaneous Two-Party Selection for Symmetric \texorpdfstring{$m=3, k=3$}{m=3, k=3}}\label{sec6b}
When all three camps hold equal inflexible shares ($a_1 = a_2 = a_3 = a$), the fully symmetric $m=3, k=3$ system is given, with $r_i \equiv \Theta(p_i - \tfrac{1}{2})(p_i - \tfrac{1}{2})$, $\tilde{a}_j = a + h_j(t+1)$, and $S = \sum_{\ell=1}^3 p_\ell^2$, by
\begin{equation}\label{eq_m3k3}
  \begin{aligned}
    h_j(t+1) &= (1 - \mu)\,h_j + (p_j - a - h_j)\tanh\!\Bigl(2\lambda a\sum_{i \neq j} r_i\Bigr), \\
    p_j(t+1) &= p_j(1 + p_j - S) + \sum_{\ell \neq j}\bigl(\tilde{a}_j\,p_\ell^2 - \tilde{a}_\ell\,p_j^2\bigr) \qquad (j \in \{1, 2, 3\}).
  \end{aligned}
\end{equation}
\begin{figure}[!htbp]
  \centering
  \includegraphics[width=0.75\linewidth]{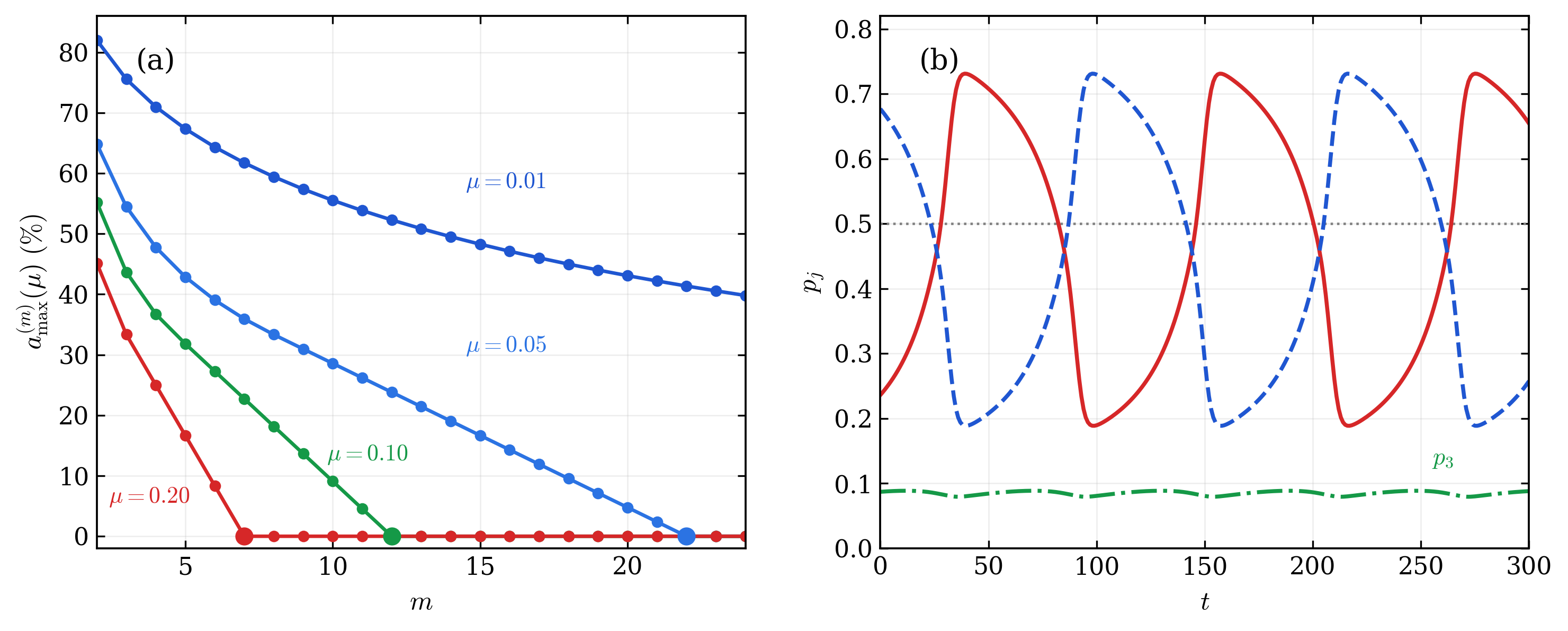}
  \caption{General-$m$ fragmentation cutoff and spontaneous two-party selection for $m=3, k=3$. (a) Resistance ceiling $a_{\max}^{(m)}(\mu)$ with circles on the horizontal axis marking $m_c(\mu)=2+1/\mu$. (b) Spontaneous breaking of $S_3$ symmetry and two-party alternation oscillation in the fully symmetric configuration ($\lambda=5, \mu=0.05, a=6\%$; red, blue, green: $p_1, p_2, p_3$).}
  \label{fig11}
\end{figure}

Even though the three camps push back isotropically against one another, no three-way cyclic alternation occurs; instead, spontaneous symmetry breaking produces two-party selection (Fig.~\ref{fig11}b). For example, at $\lambda=5, \mu=0.05, a=6\%$, the symmetric fixed point is preserved under the exact initial condition $p_1 = p_2 = p_3$, whereas any tiny initial perturbation spontaneously breaks $S_3$ symmetry so that two camps alone are selected to sustain a $50\%$ winner-alternation oscillation ($p_1, p_2 \in [18.9\%, 73.1\%]$) while the remaining camp stays pinned near the bottom as a weak third party at $8\text{--}9\%$.

\section{ABM Fluctuations and Metastable Escape at Finite Population Size \texorpdfstring{$N$}{N}}\label{sec7}

The mean-field map of the present model can be implemented directly as a finite-population ABM of size $N$. Provided the initial state satisfies $p_j(0) \ge a_j + h_j(0)$ and $h_j(0) \ge 0$, $1-\mu \in [0,1)$ and $\tanh D_j \in [0,1)$ imply via Eq.~\eqref{eq2} that $0 \le h_j(t+1) \le p_j(t) - a_j$, whence $p_j(t) - \tilde{a}_j(t) \ge 0$ and the second and third terms on the right-hand side of Eq.~\eqref{eq5} remain nonnegative. Thus, for all $(m, k, a, \lambda, \mu)$ and all $t \ge 0$, floater nonnegativity $f_j(t+1) = p_j(t+1) - a_j - h_j(t+1) \ge 0$ and population conservation $\sum_{j=1}^m p_j(t+1) = 1$ hold strictly.

\begin{figure}[!htbp]
  \centering
  \includegraphics[width=\linewidth]{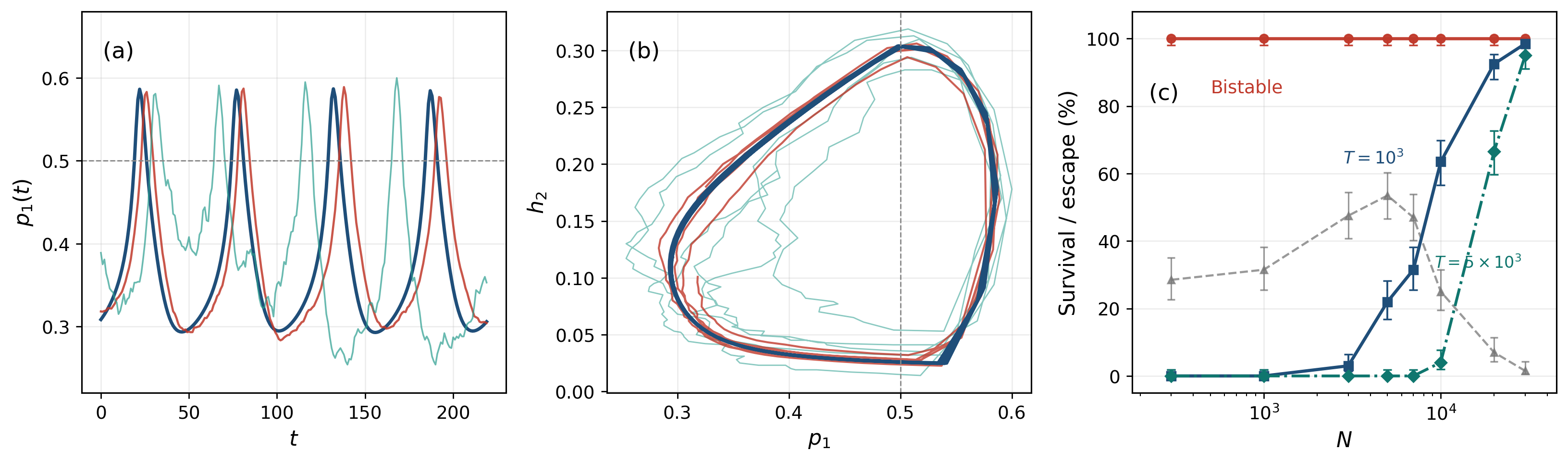}
  \caption{Finite-$N$ ABM fluctuations and stochastic escape. (a)(b) Time series and trajectory of the bistable teardrop LC ($a_1=19\%, \lambda=10, \mu=0.05$; dark blue: mean field; red: $N=30{,}000$; teal: $N=1{,}000$). (c) Oscillation survival rate ($200$ trials per $N$, Wilson $95\%$ error bars; red circles: bistable; blue squares and teal diamonds: tristable at $T=1{,}000$ and $5{,}000$; dashed gray triangles: tristable dictatorship escape rate at $T=1{,}000$).}
  \label{fig12}
\end{figure}

Under this conservation law, we performed direct synchronous ABM simulations varying population size from $N = 300$ to $30{,}000$ (integer rounding rules, binomial awakening and forgetting draws, sampling without replacement into triads, random seeds, and Wilson $95\%$ confidence intervals are detailed in Appendix~\ref{appB}) to compare resilience against finite-size fluctuations between bistable Hopf oscillations ($m=2, k=1, a_1=19\%, \lambda=10, \mu=0.05$) and tristable Hopf oscillations ($a_1=15\%, \lambda=1.9, \mu=0.05$). For the tristable oscillation, $200$ independent trials were run at each $N$, comparing survival rates and escape destinations over both $T = 1{,}000$ and $T = 5{,}000$ steps (Fig.~\ref{fig12}; initial conditions $(p_1(0), h_2(0)) = (0.52, 0.15)$ for bistable and $(0.56, 0.20)$ inside the narrow basin for tristable).

Because the bistable teardrop invariant closed curve has a broad basin of attraction, even at the smallest size $N = 300$ all trials ($100\%$) maintain oscillation without escaping to dictatorship $(1,0)$, and the mean amplitude converges as $O(N^{-1/2})$ from $0.409$ ($N=300$) to $0.360$ ($N=1{,}000$) and $0.305$ ($N=30{,}000$) toward the mean-field value $0.294$ (Figs.~\ref{fig12}a, b).

In contrast, the tristable invariant closed curve floating inside the narrow basin between the upper and lower saddles exhibits observation-time-dependent metastable escape under finite-$N$ fluctuations (Fig.~\ref{fig12}c). At $T = 1{,}000$, survival is $0\%$ for $N \le 1{,}000$, rising to $22.0\%$ at $N = 5{,}000$ ($95\%$ CI $[16.8\%, 28.2\%]$), $63.5\%$ at $N = 10{,}000$ ($[56.6\%, 69.9\%]$), $92.5\%$ at $N = 20{,}000$, and $98.5\%$ at $N = 30{,}000$. Extending the window to $T = 5{,}000$ drops survival at $N = 10{,}000$ to $4.0\%$ (median escape time $\tau_{\mathrm{med}} = 1{,}459$), reaching $66.5\%$ at $N = 20{,}000$ and $95.0\%$ at $N = 30{,}000$. Examining escape destinations at $T = 5{,}000$, escape to the lower fixed point dominates at $N = 1{,}000$ ($68.5\%$), whereas dictatorship $(1,0)$ dominates at $N = 10{,}000$ ($74.5\%$ vs.\ $21.5\%$ lower) and $N = 20{,}000$ ($32.0\%$ vs.\ $1.5\%$ lower). Conditional on escape, the dictatorship channel fraction rises monotonically with population size: $31.5\%$ ($N=1{,}000$) $\to 77.6\%$ ($N=10{,}000$) $\to 95.5\%$ ($N=20{,}000$) (the absolute dictatorship escape rate falls to $32.0\%$ at $N=20{,}000$ because survival jumps from $4.0\%$ to $66.5\%$). Thus, while bistable teardrop resistance persists even in small populations, tristable oscillation for $a < a_c^{(2)}$ is a metastable escape phenomenon whose characteristic survival scale shifts to $N \sim 10^4\text{--}2\times 10^4$ with observation time $T$.

\section{Conclusions}\label{sec8}

We have formulated an independent-agent rebel multi-opinion Galam model and analyzed the resistance mechanisms and multipolar phase structure arising from the two parameters $(\lambda,\mu)$. Although the no-rebels skeleton, namely the critical thresholds $a_c^{(m)}$ and the local stability of the dictatorship fixed point $(1,0)$, remains intact, whenever rebels act effectively, static resistance and teardrop Hopf oscillations (invariant closed curves) coexist as resistance states that halt dictatorship breakthroughs and one-sided dominance. At the same time, the symmetric-subspace strong-drive fragmentation cutoff $m_c(\mu) = 2 + 1/\mu$, transverse instability of the symmetry axis $p_B=p_C$ in the three-opinion simplex, and finite-population metastable escape of tristable oscillations ($N \sim 10^4\text{--}2\times 10^4$) delimit the domain in which resistance holds.

Numerical verification further established that left-edge extinction splits into homoclinic and SNIC bifurcations, that a nondegenerate BT point at $(9.59\%, 2.022)$ ties together local phase-space transitions, and that boundary grazing at $p_1 = 1/2$ generates subcritical nested closed curves. In addition, chaotic behavior with a positive maximal Lyapunov exponent and broadband spectrum emerges at strong driving ($\Lambda_1 = +0.1294 \pm 0.0017, \Lambda_2 = -0.0190 \pm 0.0012 < 0$ at $\lambda=300$), and the four-opinion phase diagram $(a,a,b,0)$ reveals that two-party alternation, dominant pulsation, upset alternation, and one-party monopoly form diverse coexistence phases.

As noted in Section~\ref{sec2}, the state-variable framework $h_j(t)$ can be converted directly into a power-aligning model simply by letting floaters in the dominant camp itself harden. According to our preliminary calculations, however, under this positive feedback neither oscillations nor complex bifurcations arise; only hysteresis appears, in which the dominant camp expands its effective inflexible share and locks in the regime. What generates oscillations, multipolar coexistence, and chaos is not merely the addition of an internal variable, but the direction of rebellion itself, which returns negative feedback against the dominant camp. That such an intricate bifurcation hierarchy, extending beyond one-dimensional contrarian chaos~\cite{borghesi2006} to BT unfoldings, multipolar coexistence, and higher-dimensional chaos, emerges in a model encoding the free spirit of resistance to authority feels like more than a mathematical coincidence.

Future work begins with exploring parameter space more broadly to classify how the multipolar phase diagram transforms through the behavior and interaction of multiple Bogdanov--Takens points. In particular, in regimes with three or more inflexible camps ($k \ge 3$), preliminary numerical calculations also indicate signs of hyperchaotic itinerancy with two positive Lyapunov exponents and fractal multi-basin boundaries, calling for a systematic analysis of these higher-order global bifurcation structures. Beyond this, directions include dynamics in which rebels and power-aligning agents coexist with competing positive and negative feedback, extension to state-dependent forgetting rates $\mu_j(p_j)$ incorporating the relaxation of solidarity after victory, local resistance waves on spatial or network structures, and application to three-state (bullish, bearish, and cash-refuge) market models.

\section*{Acknowledgments}
This work was supported by JSPS KAKENHI Grant No.\ JP25K07170.

\appendix
\renewcommand{\theequation}{A\arabic{equation}}
\setcounter{equation}{0}
\section{Derivation of Main Analytical Formulas}\label{appA}

\subsection{General-\texorpdfstring{$m$}{m} Resistance Ceiling and Fragmentation Cutoff (\texorpdfstring{Eqs.~\eqref{eq7}, \eqref{eq13}, \eqref{eq14}}{Eqs. (7), (17), (18)})}
Consider the symmetric subspace $p_1 = p \in (\eta, 1)$ and $p_2 = \dots = p_m = (1-p)/(m-1)$ for $k=1$ ($a_1 = a,\; a_2 = \dots = a_m = 0$) with general threshold $\eta \in (0, 1)$ (in the main text, $\eta = 1/2$). As $\lambda \to \infty$, $T_j = \tanh D_j \to 1$ ($j \ge 2$) and $T_1 = 0$ for $p > \eta$, so the fixed-point condition of Eq.~\eqref{eq2} gives $h_1^* = 0$ and $h_j^* = p_j^*/(1+\mu)$ ($j \ge 2$). Hence the total effective inflexible share is $\sum_{\ell=1}^m \tilde{a}_\ell^* = a + (1-p)/(1+\mu)$ and the sum of squares is $S = p^2 + (1-p)^2/(m-1)$. Solving the $j=1$ fixed-point condition of Eq.~\eqref{eq5}, $(p - a) S = \bigl(1 - a - \frac{1-p}{1+\mu}\bigr) p^2$, for $a$ using $S - p^2 = (1-p)^2/(m-1)$ immediately yields Eq.~\eqref{eq13}:
\[
  a(p) = p\left(1 - \frac{\mu(m-1)\, p}{(1+\mu)(1-p)}\right).
\]
Since $a(p)$ is concave on $p \in (\eta, 1)$, $a(\eta^+) > 0$ holds if and only if $\frac{\mu(m-1)\eta}{(1+\mu)(1-\eta)} < 1$, i.e., $m < m_c(\mu, \eta) = 1 + \frac{1+\mu}{\mu}\frac{1-\eta}{\eta}$. Substituting $\eta = \frac{1}{2}$ gives $m_c(\mu) = 2 + 1/\mu$ (Eq.~\eqref{eq14}). For $m=2$, solving $da/dp = 0$ yields $p^* = 1 - \sqrt{\frac{\mu}{1+2\mu}}$. For $0 < \mu \le \frac{1}{2}$ we have $p^* \ge \frac{1}{2}$, so substituting into Eq.~\eqref{eq13} gives $a_{\max}(\mu) = \bigl(\sqrt{1+2\mu} - \sqrt{\mu}\bigr)^2 / (1+\mu)$. For $\frac{1}{2} < \mu \le 1$, $p^* < \frac{1}{2}$, so the maximum is attained at the boundary $p \to \frac{1}{2}^+$, giving $a_{\max}(\mu) = a(\frac{1}{2}^+) = \frac{1}{2(1+\mu)}$ (Eq.~\eqref{eq7}).

\subsection{Jacobian and Three Bifurcation Boundaries of the Symmetric \texorpdfstring{$m=2, k=2$}{m=2, k=2} Point (\texorpdfstring{Eq.~\eqref{eq8}}{Eq. (9)})}
Around the symmetric fixed point $(p_1^*, h_1^*, h_2^*) = (\frac{1}{2}, 0, 0)$ of the full three-dimensional map for $m=2, k=2$ ($a_1 = a_2 = a \in (0,\frac{1}{4})$), introduce perturbations $\delta p = p_1 - \frac{1}{2}$ (so $p_2 = \frac{1}{2} - \delta p$), $\delta h_1 = h_1$, and $\delta h_2 = h_2$, and transform to the antisymmetric and symmetric modes $\delta h = \delta h_1 - \delta h_2$ and $\delta h_+ = \delta h_1 + \delta h_2$. The awakening terms are $D_1 = 2\lambda a\,\Theta(-\delta p)(-\delta p)$ and $D_2 = 2\lambda a\,\Theta(\delta p)\,\delta p$. Setting $q \equiv \lambda a(\frac{1}{2} - a) > 0$, for $\delta p > 0$ we have $\delta h_1' = (1-\mu)\delta h_1$ and $\delta h_2' = (1-\mu)\delta h_2 + 2q\,\delta p$ (with $1 \leftrightarrow 2$ interchanged for $\delta p < 0$). Thus the difference $D_1 - D_2 = -2\lambda a\,\delta p$ is strictly linear on both sides of $\delta p = 0$:
\[
  \delta h' = (1-\mu)\,\delta h - 2q\,\delta p, \qquad
  \delta h_+' = (1-\mu)\,\delta h_+ + 2q\,|\delta p|.
\]
Substituting $\tilde{a}_1 = a + \delta h_1'$, $\tilde{a}_2 = a + \delta h_2'$, and $S = p_1^2 + p_2^2 = \frac{1}{2} + 2\delta p^2$ into Eq.~\eqref{eq5} and expanding to first order, the coefficients of $\delta h_+$ cancel identically, leaving $\delta p' = (\frac{3}{2} - 2a)\,\delta p + \frac{1}{4}\,\delta h'$. In the three-dimensional tangent space, $\delta h_+$ therefore decouples with stable eigenvalue $1-\mu$, and although piecewise nonsmoothness at $p_1 = 1/2$ remains at second order and above, the first-order left and right Jacobians ($\delta p \to 0^\pm$) on $(\delta p, \delta h)$ coincide as
\begin{equation}\label{eqA1}
  J = \begin{pmatrix}
    \frac{3}{2} - 2a - \frac{1}{2}q & \frac{1-\mu}{4} \\[4pt]
    -2q & 1 - \mu
  \end{pmatrix}, \qquad q = \lambda a\left(\frac{1}{2} - a\right) > 0.
\end{equation}
Its trace and determinant follow immediately:
\[
  \mathrm{tr}\,J = \frac{5}{2} - 2a - \mu - \frac{1}{2}q, \qquad
  \det J = \left(\frac{3}{2} - 2a - \frac{1}{2}q\right)(1-\mu) + \frac{1-\mu}{2}q = \left(\frac{3}{2} - 2a\right)(1-\mu),
\]
so $\det J$ is independent of $\lambda$. Solving the three local bifurcation conditions of a two-dimensional discrete map sequentially gives
\begin{align*}
  \text{PF:}\quad & 1 - \mathrm{tr}\,J + \det J = \frac{1}{2}q + \mu\!\left(2a - \frac{1}{2}\right) = \frac{1}{2}\bigl[q - \mu(1 - 4a)\bigr] = 0
  \;\Longrightarrow\; \lambda_{\mathrm{PF}} = \mu\,\frac{1 - 4a}{a(\frac{1}{2}-a)}, \\
  \text{NS:}\quad & \det J = \left(\frac{3}{2} - 2a\right)(1-\mu) = 1
  \;\Longrightarrow\; 1 - \mu = \frac{2}{3 - 4a}
  \;\Longrightarrow\; \mu_H(a) = \frac{1 - 4a}{3 - 4a}, \\
  \text{Flip:}\quad & 1 + \mathrm{tr}\,J + \det J = (2-\mu)\!\left(\frac{5}{2} - 2a\right) - \frac{1}{2}q = 0
  \;\Longrightarrow\; \lambda_{\mathrm{Flip}} = \frac{2(2-\mu)(\frac{5}{2}-2a)}{a(\frac{1}{2}-a)},
\end{align*}
yielding all three formulas of Eq.~\eqref{eq8}. Independent verification via symbolic algebra (SymPy) on the full three-dimensional map and one-sided finite-difference Jacobians ($\delta p \to 0^\pm, \varepsilon = 10^{-7}$) at $(a,\mu)=(0.16, 0.05)$ and $(0.15, 0.20)$ confirmed agreement to within $2\times 10^{-7}$ for PF and NS and within $5\times 10^{-5}$ for Flip.

\renewcommand{\theequation}{B\arabic{equation}}
\setcounter{equation}{0}
\section{Numerical Methods, Bifurcation Identification, and ABM Specification}\label{appB}

\subsection{Fixed Points, Bifurcations, and Phase-Diagram Algorithms}
Interior fixed points and saddle-node (Fold) curves were computed using Newton--Raphson and bracketed bisection on the reduced fixed-point equations to residual tolerance $10^{-10}$. Local Hopf (NS) and Bogdanov--Takens (BT) points were obtained from the analytic Jacobian $J$ via $\det J = 1$ with $|\mathrm{tr}\,J| < 2$ (NS), and for the two-dimensional map $(p_1(t+1), h_2(t+1)) = (F_1(p,h;a,\lambda), F_2(p,h;a,\lambda))$ by solving the four-equation system $G : \mathbb{R}^4 \to \mathbb{R}^4,\; G(p,h,a,\lambda) = (F_1 - p,\, F_2 - h,\, \mathrm{tr}\,J - 2,\, \det J - 1)^\top = 0$ (residual $< 10^{-15}$), identifying the BT point $(a_{\mathrm{BT}}, \lambda_{\mathrm{BT}}) = (9.587\%, 2.022)$, $(p_{\mathrm{BT}}, h_{\mathrm{BT}}) = (0.6228, 0.1839)$. This point lies $+0.1228$ above the switching line $p_1 = 1/2$ and $+0.1933$ inside the floater bound $1 - p - h = 0$, ensuring local $C^\infty$ smoothness.

The Jacobian $J_{\mathrm{BT}} = \bigl(\begin{smallmatrix}1.0976 & -0.3500\\ 0.0272 & 0.9024\end{smallmatrix}\bigr)$ satisfies $\|J_{\mathrm{BT}}-I\|=0.377>0$ and $\|(J_{\mathrm{BT}}-I)^2\|=4.5\times 10^{-16}$, confirming a nontrivial Jordan block. Under the standard Euclidean inner product $\langle u, v\rangle = u^\top v$, choosing $(J_{\mathrm{BT}}-I)q_0 = 0,\; (J_{\mathrm{BT}}-I)q_1 = q_0$ ($\|q_0\|_2 = 1$) and the biorthogonal left basis $(J_{\mathrm{BT}}^\top - I)p_1 = 0,\; (J_{\mathrm{BT}}^\top - I)p_0 = p_1$ ($\langle p_0, q_0\rangle = \langle p_1, q_1\rangle = 1,\; \langle p_0, q_1\rangle = \langle p_1, q_0\rangle = 0$), and transforming via $x = x_{\mathrm{BT}} + \xi q_0 + \eta q_1$ into Kuznetsov's discrete BT normal form~\cite{kuznetsov2023} ($\xi' = \xi + \eta + \cdots,\; \eta' = \eta + a_2 \xi^2 + b_2 \xi\eta + \cdots$), we evaluate the quadratic coefficients from $B(u,v) = D^2 F(x_{\mathrm{BT}})[u,v]$ as $a_2 = \frac{1}{2}\langle p_1, B(q_0,q_0)\rangle = +0.075181 \pm 5\times 10^{-7}$ and $b_2 = \langle p_0, B(q_0,q_0)\rangle + \langle p_1, B(q_0,q_1)\rangle = -1.99838 \pm 2\times 10^{-5}$ (step $\varepsilon = 10^{-4}\text{--}10^{-6}$, $a_2 b_2 = -0.1502 < 0$), confirming nondegeneracy. Parameter transversality was verified both by the $4\times 4$ Jacobian $DG = \partial G/\partial(p,h,a,\lambda)$ giving $\det DG = -6.86\times 10^{-4} \neq 0$ (stable to six digits over $\varepsilon = 10^{-5}\text{--}10^{-7}$) and by the $2\times 2$ unfolding Jacobian $M_{\mathrm{trans}} = \bigl(\begin{smallmatrix}\langle p_1, F_a\rangle & \langle p_1, F_\lambda\rangle \\ \langle p_0, F_a\rangle + \langle p_1, J_a q_0\rangle & \langle p_0, F_\lambda\rangle + \langle p_1, J_\lambda q_0\rangle\end{smallmatrix}\bigr)$ giving $\det M_{\mathrm{trans}} = +6.3\times 10^{-5} \neq 0$.

The homoclinic extinction point $a_{\mathrm{hom}} = 13.2695\% \pm 10^{-4}\%$ was located by bisecting the reversal of the upper saddle's inner unstable manifold $W^u_-$ from dictatorship escape ($\Delta a < 0$) to closed-curve capture ($\Delta a > 0$) (closest saddle approach $6\times 10^{-5}\text{--}1.1\times 10^{-4}$ at $\Delta a = \pm 10^{-5}$), and the range sensitivity of the logarithmic period fit $T(a) = c_0 - c_1 \ln\Delta a$ was checked across $n=14$ log-spaced points: $c_1 = 26.262 \pm 0.005,\; c_0 = -60.58 \pm 0.05$ ($1 - R^2 < 10^{-6}$) on $\Delta a \in [10^{-5}, 5\times 10^{-4}]$; $c_1 = 26.159 \pm 0.029,\; c_0 = -59.55 \pm 0.26$ ($1 - R^2 = 1.5\times 10^{-5}$) on $[10^{-5}, 3\times 10^{-3}]$; and $c_1 = 26.084 \pm 0.034,\; c_0 = -59.02 \pm 0.27$ ($1 - R^2 = 2.0\times 10^{-5}$) on $[5\times 10^{-5}, 3\times 10^{-3}]$, converging monotonically toward $1/\ln\mu_u = 26.299$ as the window narrows.

The SNIC bifurcation was verified via the eigenvalues $\{1, 1-\mu\}$ of the lower saddle-node $(0.2929, 0)$ at $a = a_c^{(2)}$, the absence of closed curves for $\Delta a < 0$, and the fit $C = 3.752 \pm 0.006$ ($\Delta a \in [2\times 10^{-6}, 2\times 10^{-3}], R^2 = 0.99997$) against the theoretical bottleneck coefficient $\pi\, 2^{1/4} = 3.736$. The inner unstable closed curve in Fig.~\ref{fig3}(d) was extracted by radial bisection of the basin boundary from the stable interior spiral to tolerance $10^{-6}$.

The two-parameter multiparty phase diagram (Fig.~\ref{fig8}) was computed on a $1440\times 1440$ grid ($10{,}000$ transient steps, $800$ observation steps) and the forgetting-rate dependence diagram (Fig.~\ref{fig10}) on a $720\times 720$ grid ($10{,}000$ transient steps, $600$ observation steps; the thin $\mathrm{III}_1$ filament at $\mu=0.07$ was traced via a local high-resolution scan), classifying asymptotic states from three initial floater-share ratios $(0.58, 0.32, 0.05, 0.05)$, $(0.14, 0.05, 0.76, 0.05)$, and $(0.06, 0.04, 0.05, 0.85)$ ($h_j(0)=0$). Classification criteria were: ``$50\%$ alternation'' if two or more camps exceed $p_j > 0.502$; ``pulsation'' if not alternating but $\max_j(p_{j,\max}-p_{j,\min}) > 0.015$; ``stalemate'' if non-oscillatory with $\max_j p_j \le 0.502$; and ``one-party monopoly'' if non-oscillatory with $\max_j p_j > 0.502$.

Varying the amplitude threshold across $0.001, 0.005, 0.01$, the observation window across $500, 1{,}000, 2{,}000$ steps, and coarser grids ($60\times 60$ to $100\times 100$) preserved all six classes ($\mathrm{I, II, III, IV_1, IV_2, V}$ with $\mathrm{III} = \mathrm{III}_1 \cup \mathrm{III}_2$), with area-share variations $\le 0.2$ percentage points for $\mathrm{II, IV_1, IV_2, V}$ and $\le 0.6$ percentage points along the $\mathrm{I}$--$\mathrm{III}$ boundary across windows $500\text{--}2{,}000$ (inverted pulsation $\mathrm{III}_2$ was tracked to $t = 20{,}000$ steps to confirm it is not a transient).

\subsection{Lyapunov Spectrum and Chaos Verification}
In the strong-drive regime of the symmetric $m=2, k=2$ model ($a=15\%, \mu=0.20, \lambda=300$), the three-dimensional Lyapunov spectrum $(\Lambda_1, \Lambda_2, \Lambda_3)$ in the reduced tangent space $(\delta p_1, \delta h_1, \delta h_2)$ was computed via deterministic IEEE~754 double-precision (float64) Benettin QR re-orthonormalization at every step with no random numbers. To treat piecewise smoothness at $p_1 = 1/2$ rigorously, the analytic one-sided Jacobian was evaluated directly on $p_1 > 1/2$ and $p_1 < 1/2$ ($0$ steps out of $5\times 10^4$ fell within $|p_1 - 1/2| < 10^{-10}$, and the maximum discrepancy from central differences at $\varepsilon = 10^{-7}$ was $7.7\times 10^{-6}$). From eight initial conditions selected among the 16 combinations of $\delta \in \{-0.05, -0.02, 0.02, 0.05\}$ and $h_1(0) \in \{0, 0.10\},\, h_2(0) \in \{0, 0.15\}$, averaging over $T = 5\times 10^4$ steps after $10^4$ transients yielded $\Lambda_1 = +0.1294 \pm 0.0017$, $\Lambda_2 = -0.0190 \pm 0.0012$, and $\Lambda_3 = -2.0587 \pm 0.0028$ (mean $\pm$ SD; Kaplan--Yorke dimension $D_{\mathrm{KY}} \approx 2.054$). Because $\Lambda_2 \le -0.0165 < 0$ on all eight trajectories, the dynamics is inconsistent with a quasiperiodic two-torus over the tested initial conditions and integration times.

In the $\lambda$-sweep diagram of Fig.~\ref{fig5}(b), $\Lambda_{\max}$ was evaluated at each $\lambda$ over $6{,}000$ steps after $5{,}000$ transient steps and $400$ tangent-alignment steps, identifying intervals with $\Lambda_{\max} < 0$ as periodic windows.

Furthermore, a one-sided Welch power spectrum of the $32{,}768$-point mean-subtracted time series $p_1(t) - \bar{p}_1$ at $\lambda=300$ (Hann window of length $4{,}096$, $50\%$ overlap, frequency resolution $\Delta f = 1/4{,}096 \approx 2.44\times 10^{-4}$ cycles/step, $K = 2{,}049$ bins) gave normalized spectral entropy $H_{\mathrm{spec}} = -\sum_{k=1}^K \tilde{P}_k \ln\tilde{P}_k / \ln K = 0.8205$ ($\tilde{P}_k = P_k / \sum_\ell P_\ell$), with the top five bins accounting for only $6.57\%$ of total power and the remaining $93.43\%$ residing in the broadband continuum, corroborating chaotic behavior under these numerical conditions.

\subsection{Complete Update Rules of the Agent-Based Model (ABM)}
In the finite-population ABM with $\sum_{j=1}^m a_j < 1$, $N$ discrete agents are partitioned at each step $t$ into inflexibles $N_{I_j}$, rebels $N_{R_j}(t)$, and floaters $N_{F_j}(t)$ ($j = 1,\dots,m$), tracking $N_j(t) = N_{I_j} + N_{R_j}(t) + N_{F_j}(t)$ and $p_j(t) = N_j(t)/N$.

Initialization follows a unique deterministic procedure: (i) fix $N_{I_j} = \lfloor a_j N + \tfrac{1}{2}\rfloor$ (if $\sum_j N_{I_j} > N$, decrement by $1$ in descending order of rounding excess $N_{I_j} - a_j N$, breaking ties by larger index; the general rounding error is $|N_{I_j}/N - a_j| \le 1/(2N)$, and for $a_1 = 0.15$ and $0.19$ across all $N \in [300, 30{,}000]$ in Fig.~\ref{fig12}, $a_1 N$ is an exact integer with zero error); (ii) allocate total camp counts $N_j(0)$ subject to $N_j(0) \ge N_{I_j}$ from $p_j(0) N$ via the largest-remainder (Hamilton) method (breaking ties by smaller index) so that $\sum_j N_j(0) = N$ holds strictly; (iii) partition within each camp via $N_{R_j}(0) = \min\bigl(\lfloor h_j(0) N + \tfrac{1}{2}\rfloor,\, N_j(0) - N_{I_j}\bigr)$ and $N_{F_j}(0) = N_j(0) - N_{I_j} - N_{R_j}(0) \ge 0$ (which leaves $N_j(0)$ and $N$ unchanged, with $O(N^{-1})$ capping bias that never occurs when $f_j(0) > 1/N$).

The one-step correspondence with the mean-field map~\eqref{eq5} follows by taking expectations conditioned on the post-Stage-1 state $\mathcal{F}_t'$ (total camp counts $N_j = N\tilde{a}_j + N F_j = N p_j$ are unchanged by Stage~1, with $\tilde{a}_j = (N_{I_j} + N_{R_j}')/N$ and $F_j = N_{F_j}'/N = p_j - \tilde{a}_j$). Under Stage-2 partitioning into triads without replacement, each agent enters a triad with probability $q_N = 3\lfloor N/3\rfloor / N = 1 - r/N$ ($r = N \bmod 3$). Introducing $Q_\ell \equiv \frac{N_\ell(N_\ell-1)}{(N-1)(N-2)}$, linearity of expectation yields: (1) inflexibles and rebels of opinion $j$ ($N\tilde{a}_j$ agents) always retain opinion $j$; (2) floaters of opinion $j$ ($N F_j$ agents) retain opinion $j$ except with probability $q_N \sum_{\ell \neq j} Q_\ell$ when both partners hold the same rival opinion $\ell \neq j$; and (3) floaters of rival opinions $k \neq j$ ($N(1 - \sum_\ell \tilde{a}_\ell - F_j)$ agents) convert to opinion $j$ with probability $q_N Q_j$. Summing and dividing by $N$ gives the inflow--outflow identity
\begin{align}
  \mathbb{E}\bigl[p_j(t+1)\mid \mathcal{F}_t'\bigr]
  &= \tilde{a}_j + F_j\left(1 - q_N \sum_{\ell\neq j} Q_\ell\right)
     + \left(1 - \sum_{\ell=1}^m \tilde{a}_\ell - F_j\right) q_N Q_j \label{eqB1} \\
  &= \tilde{a}_j + F_j\left(1 - q_N \sum_{\ell=1}^m Q_\ell\right)
     + \left(1 - \sum_{\ell=1}^m \tilde{a}_\ell\right) q_N Q_j, \notag
\end{align}
where the second line algebraically merges the $-F_j$ inflow term into the outflow sum. Substituting $q_N = 1 - r/N$ and $Q_\ell = p_\ell^2 + \frac{p_\ell(3p_\ell-1)}{N} + O(N^{-2})$ shows that the systematic difference between the one-step conditional expectation and Eq.~\eqref{eq5}, including both the $r/N$ remainder and finite-population without-replacement corrections, vanishes as $O(N^{-1})$ (while single-realization noise scales as $O(N^{-1/2})$).

Integer ABM feasibility (nonnegativity and population conservation) is guaranteed at all times independently of mean-field simplex invariance by: (a) constancy of $N_{I_j}$, (b) intra-camp transitions $R_j \leftrightarrow F_j$ in Stage~1, (c) opinion changes restricted to floaters in Stage~2, and (d) invariance of the $r$ remainder agents. Each discrete step $t \to t+1$ updates synchronously in two stages:
\begin{enumerate}
  \item \emph{Stochastic forgetting and awakening:} Compute $D_j(t)$ from current global shares $p_i(t)$ via Eq.~\eqref{eq3}, draw the number of reverting rebels $K_j^{\mathrm{ret}} \sim \mathrm{Bin}(N_{R_j}(t),\, \mu)$ and independently the number of awakening floaters $K_j^{\mathrm{aw}} \sim \mathrm{Bin}(N_{F_j}(t),\, \tanh D_j(t))$, and update $N_{R_j}' = N_{R_j}(t) - K_j^{\mathrm{ret}} + K_j^{\mathrm{aw}}$ and $N_{F_j}' = N_{F_j}(t) + K_j^{\mathrm{ret}} - K_j^{\mathrm{aw}}$, strictly preserving integer nonnegativity.
  \item \emph{Three-agent majority-rule discussion:} Randomly permute all $N$ agents without replacement into $\lfloor N/3\rfloor$ disjoint triads (leaving $N \bmod 3$ agents unchanged). Whenever two or more agents in a triad share opinion $j^*$, any floater in the triad adopts $j^*$ while inflexibles and rebels retain their opinions; in a three-way tie, all three retain their opinions.
\end{enumerate}
In Fig.~\ref{fig12}, $200$ independent trials with distinct pseudorandom seeds were run at each $N$ for $T = 1{,}000$ and $T = 5{,}000$ steps. Error bars for the survival rate $\hat{q} = s/n$ ($n=200$) use the Wilson $95\%$ confidence interval
\[
  \frac{\hat{q} + \frac{z^2}{2n} \pm z\sqrt{\frac{\hat{q}(1-\hat{q})}{n} + \frac{z^2}{4n^2}}}{1 + \frac{z^2}{n}}, \qquad z = 1.96.
\]

\end{document}